\documentclass[11pt]{article}
\usepackage[margin=1in]{geometry}
\usepackage[T1]{fontenc}
\usepackage{lmodern}
\usepackage{microtype}
\usepackage{amsmath,amssymb,amsfonts,amsthm}
\usepackage{algorithm}
\usepackage{algorithmic}
\usepackage{graphicx}
\usepackage{xcolor}
\usepackage{booktabs}
\usepackage{array}
\usepackage{enumitem}
\usepackage{tikz}
\usetikzlibrary{arrows.meta,decorations.pathreplacing}
\usepackage{pgfplots}
\pgfplotsset{compat=1.18}
\usepackage{subcaption}
\definecolor{darkpink}{HTML}{C2185B}
\definecolor{navy}{HTML}{14275E}
\usepackage[numbers,sort&compress]{natbib}
\usepackage[colorlinks=true,allcolors=blue!50!black]{hyperref}

\pgfplotsset{
  qlu axis/.style={
    axis x line*=bottom,
    axis y line*=left,
    tick label style={font=\scriptsize},
    label style={font=\footnotesize},
    title style={font=\footnotesize, yshift=-2pt},
    tick align=outside,
    major tick length=2pt,
    minor tick style={draw=none},
    ymajorgrids,
    grid style={draw=gray!20, line width=0.25pt},
    line width=0.45pt,
  },
  qlu legend/.style={
    font=\footnotesize,
    draw=none,
    fill=none,
    legend cell align=left,
    /tikz/every even column/.append style={column sep=0.7em},
  },
  qlu dir/.style={navy, semithick, dashed, no marks},
  qlu emu/.style={navy, semithick, mark=diamond*, mark size=1.8pt, mark options={fill=navy}},
  qlu ir pass/.style={black, semithick, mark=triangle*, mark size=1.7pt},
  qlu ir fallback/.style={black, only marks, mark=triangle, mark options={solid,fill=white}, mark size=1.8pt},
  qlu ir transition/.style={black, densely dotted, semithick, no marks},
  qlu fixed/.style={darkpink, semithick, densely dashed, mark=square, mark options={solid,fill=white}, mark size=1.7pt},
  qlu selected/.style={darkpink, thick, mark=square*, mark size=1.6pt, mark options={fill=darkpink}},
  qlu fail region/.style={fill=gray!15, draw=none},
  qlu dir bar/.style={fill=navy!70, draw=navy, line width=0.2pt, bar shift=0pt},
  qlu emu bar/.style={fill=navy!25, draw=navy, line width=0.2pt, bar shift=0pt},
  qlu pass bar/.style={fill=darkpink!70, draw=darkpink, line width=0.2pt, bar shift=0pt},
  qlu selection bar/.style={fill=darkpink!20, draw=darkpink, line width=0.2pt, bar shift=0pt},
  qlu fail bar/.style={fill=white, draw=black!55, densely dashed, bar shift=0pt},
}

\newcommand{\Ahat}{\widehat{A}}
\newcommand{\Lhat}{\widehat{L}}
\newcommand{\Uhat}{\widehat{U}}

\newcommand{\cond}{\operatorname{cond}}
\newcommand{\kest}{k_{\rm est}}
\newcommand{\norm}[1]{\left\|#1\right\|}
\newcommand{\abs}[1]{\left|#1\right|}
\newcommand{\Sprod}[3]{\mathcal{S}_{#1}\!\left(#2,#3\right)}
\newcommand{\etarem}{\eta_{\mathrm{rem}}}
\newcommand{\Ldelta}{\Lambda_{\delta}}
\newcommand{\Expect}{\mathbb{E}}

\newtheorem*{theorem}{Theorem}

\title{Just Enough Accuracy for Iterative Refinement}
\author{Joseph McLaughlin\\University of Oregon\\\texttt{jmclaug2@uoregon.edu}
\and Willow Holton\\University of Oregon\\\texttt{wch@uoregon.edu}
\and Jee Whan Choi\\University of Oregon\\\texttt{jeec@uoregon.edu}}
\date{December 2026}

\begin{document}
\maketitle

\begin{abstract}
Mixed-precision iterative refinement (MPIR) factorizes a matrix in low precision and recovers working accuracy through residual corrections.
When refinement does not converge, existing solvers fall back to an FP64 factorization.
On GPUs with weak native FP64, this fallback costs an order of magnitude more than the refinement it replaces, and it provides far more accuracy than refinement requires.
We replace it with an integer-sliced LU factorization on tensor cores, whose accuracy is adjustable at about eight bits per slice level.
Our solver, QLU-IR, retains only as many levels as refinement requires.
It starts from a depth suggested by a condition estimate and accepts a depth only after refinement from it has passed an acceptance test.
Our error analysis relates the slicing depth to the propagated factorization error that governs refinement.
Under stochastic rounding, it yields a criterion for a depth that is sufficient with prescribed probability, given bounds on the accumulated slicing error.
On the problems where hardware-precision refinement fails, one or two slice levels beyond FP32 accuracy, about 32 to 40 bits in total, restore convergence.
There, on an NVIDIA B300, QLU-IR is up to $6.6\times$ faster than native FP64 and up to $6.2\times$ faster than FP64 emulation.
\end{abstract}

\section{Introduction}

Dense linear solvers on GPUs increasingly rely on low-precision arithmetic.
Mixed-precision iterative refinement (MPIR) computes the factorization in low precision and recovers working accuracy through inexpensive residual corrections~\cite{langou2006,carson2017,carson2018,haidar2018,haidar2020,highammary2022}.
For matrices too ill-conditioned for the low-precision factorization, refinement does not converge, and existing solvers fall back to a factorization in FP64.

This fallback is increasingly costly.
Recent GPUs devote a growing share of their throughput to low-precision and integer tensor cores, while native FP64 throughput has stagnated or declined~\cite{nvidiahgx}.
The time to solution can therefore change abruptly with the conditioning of the problem.
On an NVIDIA B300, vendor refinement solves a radial-basis collocation system of order $32768$ in under one second.
A small change in the shape parameter of the basis causes every refinement mode to fail, and the FP64 solve then takes $22.8$~s.
The same FP64 solve takes $0.93$~s on a B200.

The FP64 fallback provides far more accuracy than refinement requires.
Refinement needs only a factorization accurate enough for the iteration to converge, yet hardware offers no precision between FP32, with 24 bits, and FP64, with 53 bits.
Integer-sliced arithmetic can supply the missing accuracy.
The Ozaki scheme represents each operand as a sum of 8-bit slices and evaluates the slice products on integer tensor cores~\cite{ozaki2012,ootomo2024}.
Each retained slice level adds about eight bits of accuracy and a further set of integer products.
The number of levels, the slicing depth, therefore determines both the accuracy and the cost of the factorization.
Existing sliced LU factorizations choose this depth to reproduce FP64~\cite{luszczek2025,schwarz2026adp}, and vendor emulation lets the user reduce the number of mantissa bits~\cite{cusolver}.
Neither chooses the accuracy from what refinement requires.

In this work, we address this problem by replacing the FP64 fallback with an integer-sliced LU factorization that retains only as many slice levels as refinement requires.
Our solver, QLU-IR, selects that number at run time.
It starts from a depth suggested by a condition estimate and accepts a depth only after refinement from it has converged to the required accuracy.
On the collocation system above, QLU-IR takes $3.6$~s.

Our error analysis shows that refinement is governed by the propagated factorization error, that is, the factorization residual propagated through the inverse of the matrix.
Under stochastic rounding (SR), we bound this error and obtain a criterion for a depth that is sufficient with prescribed probability.

This work makes three contributions:
\begin{enumerate}
\item \textbf{QLU-IR.} We implement QLU, a blocked integer-sliced LU factorization for Hopper and Blackwell GPUs.
Its accuracy is set by its slicing depth, and its block row slices only a correction term.
QLU-IR is a refinement solver built on QLU that selects the depth at run time.
\item \textbf{Error analysis.} We show how the slicing errors of the factorization enter the propagated error that governs refinement.
Under SR, these errors decompose exactly into terms with zero mean, so that their variances add rather than their magnitudes.
From this we derive a criterion for a depth that is sufficient with prescribed probability.
In every tested case, this depth also suffices under round-to-nearest (RN), which QLU-IR uses.
\item \textbf{Evaluation.} On three GPUs and against every mode of vendor refinement, we identify the problems on which an intermediate accuracy reduces the time to solution.
Hardware-precision refinement fails where its factorization leaves many eigenvalues of the preconditioned matrix away from one, and there one or two slice levels beyond FP32 accuracy restore convergence.
On an NVIDIA B300, QLU-IR is up to $6.6\times$ faster than native FP64.
As the fallback of vendor refinement, it takes $4.5$~s, against $23.7$~s for the FP64 fallback.
\end{enumerate}

\subsection{Background and Related Work}
\label{sec:background}
Iterative refinement improves an approximate solution of $Ax=b$ by repeatedly evaluating a residual and applying a correction through an existing factorization~\cite{wilkinson1963,moler1967}.
In MPIR, the factorization is computed at precision $u_f$, the solution is held at working precision $u$, and the residual is evaluated at precision $u_r\le u$.
Stationary refinement applies each correction by a solve with the factors, and GMRES-based refinement uses the factors to precondition GMRES.
With $\kappa(A)=\norm{A}\norm{A^{-1}}$ the condition number, stationary refinement converges rapidly when $\kappa(A)u_f\ll1$~\cite{langou2006}, and GMRES-based refinement extends the admissible range to approximately $\kappa\lesssim u_f^{-1}u^{-1/2}$~\cite{carson2017,carson2018}, or $u^{-1/3}u_f^{-2/3}$ when the preconditioner is applied in working precision~\cite{amestoy2024five}.
We call MPIR at a hardware factorization precision (FP16, TensorFloat-32 (TF32) or FP32) hardware-precision refinement, and the FP64 factorization used when it fails the FP64 fallback.

The Ozaki scheme represents each operand as a sum of narrow slices and evaluates the slice products by lower-precision matrix multiplication~\cite{ozaki2012}.
Recent implementations emulate higher-precision matrix multiplication (GEMM) on FP16 or integer tensor cores~\cite{mukunoki2020tc,ootomo2024,uchino2025}, and Ozaki-II reduces the number of products by modular arithmetic~\cite{ozaki2ii}.
Direct INT8 LU requires approximately seven slices to pass the residual check of the High-Performance Linpack (HPL) benchmark and more to reproduce native FP64 results~\cite{luszczek2025}, and adaptive vendor implementations choose the number of slices of each GEMM to obtain FP64-equivalent accuracy~\cite{schwarz2026adp}.
An analysis of integer-sliced products shows that the number of slices block LU needs to pass the HPL residual check is matrix dependent and can sometimes be reduced, and that the two operands of a product can use different numbers of slices~\cite{abdelfattah2025}.
These factorizations select the number of slices to reach a target product or factorization accuracy, whereas QLU-IR derives it from the convergence requirements of refinement.

Analyses of approximate factorizations replace $u_f$ by an explicit factorization-error parameter~\cite{amestoy2023}, multistage schemes change the refinement method when the iteration stalls~\cite{oktay2022multistage}, and adaptive-precision preconditioners vary the precision within the preconditioner~\cite{khan2023adaptive}.
These analyses take the factorization error as an input~\cite{carson2017}.
We derive that input from the slicing arithmetic itself, and their convergence criteria then apply unchanged.
Error-explicit refinement~\cite{mclaughlin2026rir} changes how the high-precision operator is represented during refinement, and Lee et al. change the precision of the residual at run time from the behavior of refinement~\cite{lee2018jetcas}.
The present work instead changes the accuracy of the factorization and accepts it by a test on refinement.

\section{Integer-Sliced LU Factorization}
\label{sec:factor}

Consider a linear system $Ax=b$ with $A\in\mathbb R^{n\times n}$ nonsingular, and let the computed LU factorization with row permutation matrix $P$ and computed factors $\Lhat$ and $\Uhat$ satisfy
\begin{equation}
\label{eq:intro-factor}
\Ahat=P^\top\Lhat\Uhat=A-R,
\end{equation}
where $R$ is the factorization residual.
This section describes QLU, the integer-sliced LU factorization of QLU-IR, and Eqs.~\eqref{eq:local-residual}--\eqref{eq:global-residual} show how the errors of its two sliced computations, the block row and the trailing update, enter $R$.

\subsection{Blocked LU with Integer-Sliced Products}
\textit{Storage and working precision.} The matrix, the factors and the iterates are stored in DF32, which represents each value as the unevaluated sum of two FP32 numbers.
The format has unit roundoff $2^{-49}$, and its sums and products, built from error-free transformations, have relative errors bounded by small multiples of it~\cite{joldes2017dw}.
We call DF32 the storage precision.
Refinement residuals and the triangular solves with the factors are also evaluated in DF32, so in the notation of Sec.~\ref{sec:background} $u=u_r=2^{-49}$.
QLU-IR thus uses no FP64 arithmetic and is independent of native FP64 throughput.
Its limiting accuracy is $2^{-49}$, against $2^{-53}$ for FP64.

\textit{Blocked factorization.} We consider blocked right-looking LU of $A$ with panel width $n_b$.
At factorization step $\ell$, the active matrix $S_\ell$ is the trailing submatrix that remains to be factorized; after the row interchanges of that step we partition it as
\begin{equation}
\label{eq:block-partition}
S_\ell=
\begin{pmatrix}
S_{11}&S_{12}\\
S_{21}&S_{22}
\end{pmatrix},
\end{equation}
where $S_{11}$ is of order $n_b$ and the step index $\ell$ is omitted from the blocks.
The panel factorization of $[S_{11};S_{21}]$ and the row interchanges are performed in the storage precision~\cite{lopez2023}, and produce the computed factors $\Lhat_{11}$ (unit lower triangular), $\Uhat_{11}$, and $\Lhat_{21}$.
The block row $\Uhat_{12}$ is computed as described in Sec.~\ref{subsec:blockrow}.

\textit{Sliced products.} Each operand $X$ of a sliced product is decomposed recursively.
Set $r^X_{-1}=X$; for $p=0,1,\ldots$, the slice $X^{(p)}$ is the quantization of $r^X_{p-1}$ to an INT8 matrix with a scaling factor, and $r^X_p:=r^X_{p-1}-X^{(p)}$ is the residual left after level $p$.
Slices $Y^{(q)}$ and residuals $r^Y_q$ of a second operand $Y$ are defined in the same way.
For matrices $X$ and $Y$, let $\Sprod{k}{X}{Y}$ denote the triangular integer-sliced product $\sum_{p+q<k}X^{(p)}Y^{(q)}$, which retains the slice pairs $(p,q)$ with $p+q<k$ and requires $k(k+1)/2$ INT8 GEMMs.
We call $k$ the slicing depth, or simply the depth, and one increment of $k$ a slice level; $k$ corresponds to the number of slices of Ozaki-scheme LU~\cite{luszczek2025}.
Under RN, each level carries approximately $t=\log_2 254\approx7.99$ bits; under SR the available range is approximately one bit smaller.
Depth 3 carries about the 24 bits of FP32.
A factorization of depth $k=7$, the smallest $k$ with $7.99k\ge49$, is said to be at storage precision.

\textit{Trailing update.} The trailing update is evaluated as
\begin{equation}
\label{eq:trailing-update}
\begin{aligned}
C_\ell&:=\Sprod{k_T}{\Lhat_{21}}{\Uhat_{12}}=\Lhat_{21}\Uhat_{12}-\Delta^{22}_\ell,\\
\widehat S_{\ell+1}&=\mathrm{fl}(S_{22}-C_\ell),
\end{aligned}
\end{equation}
where $k_T$ is the trailing-update depth, $\Delta^{22}_\ell$ is the error of the sliced product, taken as exact minus computed, $\mathrm{fl}(\cdot)$ denotes rounding to storage precision, and $\widehat S_{\ell+1}$ is the next active matrix.
Unless stated otherwise, the depth of a QLU factorization refers to $k_T$.

\subsection{Computation of the Block Row}
\label{subsec:blockrow}
The conventional block row is obtained by a triangular solve with $\Lhat_{11}$.
An inverse-product implementation instead forms $J_\ell S_{12}$, where $J_\ell$ is the computed inverse of $\Lhat_{11}$.
Writing $J_\ell=I+G_\ell$, the leading term $S_{12}$ is already available in storage precision, so we slice only the correction $G_\ell S_{12}$,
\begin{equation}
\label{eq:sliced-u12}
\begin{aligned}
\widetilde U_{12}&:=J_\ell S_{12}=S_{12}+G_\ell S_{12},\\
\Uhat_{12}&:=S_{12}+\Sprod{k_B}{G_\ell}{S_{12}}=\widetilde U_{12}-\Delta^{12}_\ell,
\end{aligned}
\end{equation}
where $\widetilde U_{12}$ is the unsliced block row, $k_B$ is the block-row depth, and $\Delta^{12}_\ell$ is the error of the computed block row, again taken as exact minus computed.

\subsection{Residual of the Sliced Factorization}
The local factorization residual of step $\ell$ is the residual of the one-step block factorization identity,
\begin{equation}
\label{eq:local-def}
R^{\rm loc}_\ell:=S_\ell-
\begin{pmatrix}\Lhat_{11}&0\\\Lhat_{21}&I\end{pmatrix}
\begin{pmatrix}\Uhat_{11}&\Uhat_{12}\\0&\widehat S_{\ell+1}\end{pmatrix}.
\end{equation}
Let $R^{\rm store}_\ell$ collect the rounding errors of the storage-precision operations of the step, namely the panel factorization, the construction of $J_\ell$, and the subtraction in~Eq.~\eqref{eq:trailing-update}.
In particular,
\begin{equation}
R^{\rm store}_{\ell,12}:=S_{12}-\Lhat_{11}\widetilde U_{12},
\end{equation}
and $R^{\rm store}_{\ell,22}:=(S_{22}-C_\ell)-\mathrm{fl}(S_{22}-C_\ell)$ is the rounding error of the subtraction in~Eq.~\eqref{eq:trailing-update}.

Substituting $\Uhat_{12}=\widetilde U_{12}-\Delta^{12}_\ell$ and~Eq.~\eqref{eq:trailing-update} into~Eq.~\eqref{eq:local-def} gives the local residual
\begin{equation}
\label{eq:local-residual}
R^{\rm loc}_\ell
=R^{\rm store}_\ell+
\begin{pmatrix}
0 & \Lhat_{11}\Delta^{12}_\ell\\
0 & -\Delta^{22}_\ell
\end{pmatrix},
\end{equation}
and accumulating the local residuals over the steps, as in the standard analysis of blocked LU~\cite{higham2002asna}, gives the global residual
\begin{equation}
\label{eq:global-residual}
R=\sum_\ell P_{\le\ell}^\top\iota_\ell(R^{\rm loc}_\ell),
\end{equation}
where $P_{\le\ell}$ is the product of the row interchanges through step $\ell$ and $\iota_\ell$ places a step-$\ell$ matrix in the corresponding trailing rows and columns of an $n\times n$ matrix, in the row ordering after step $\ell$.
Later interchanges cancel in~Eq.~\eqref{eq:global-residual}, so the embedding of a step-$\ell$ residual depends only on pivots chosen through step $\ell$.

The trailing update does not introduce the block-row error a second time.
The computed $\Uhat_{12}$ is the exact block row of a slightly perturbed $S_{12}$, and because the trailing update uses the same computed block row, the perturbation enters the factorization only once.

\section{Accuracy Analysis}
\label{sec:analysis}
Define the propagated factorization error, or propagated error for short,
\begin{equation}
\label{eq:intro-E}
E:=A^{-1}R.
\end{equation}
The convergence of refinement is determined by $E$, not by $R$ alone.
Two factorizations with the same residual norm can differ widely in their convergence, because $A^{-1}$ amplifies some components of the residual far more than others.
Since $\Ahat=A(I-E)$, the preconditioned matrix~\cite{carson2017} is
\begin{equation}
\label{eq:intro-M}
B:=\Ahat^{-1}A=(I-E)^{-1},
\end{equation}
and the error $e_i=x_i-x$ of the $i$th iterate of stationary refinement, with $x=A^{-1}b$, satisfies $e_{i+1}=Me_i$ for the iteration matrix $M:=I-B=-\Ahat^{-1}R=-(I-E)^{-1}E$.
Stationary refinement converges for every initial error if and only if $\rho(M)<1$~\cite{higham2002asna,carson2017}, where $\rho(\cdot)$ is the spectral radius, and the norm condition $\norm{E}_2<1/2$ implies $\norm{M}_2\le\norm{E}_2/(1-\norm{E}_2)<1$.

\subsection{Martingale Structure of the Truncation Error}
\label{subsec:martingale}
To bound $\norm{E}_2$ in terms of the depth, we analyze the slicing errors under SR, where their second moments add, whereas a deterministic bound adds their magnitudes.
In the slicing recursion of Sec.~\ref{sec:factor}, each slice $X^{(p)}$ is then obtained by stochastic quantization of $r^X_{p-1}$.
The stochastic-rounding assumption is that each slice entry rounds the scaled residual to one of the two adjacent quantization levels, that the quantization step is fixed before the random draw, that no clipping or saturation occurs, and that the draw is unbiased conditionally on all previous draws.
Independence of the draws is not required.
Fix an entry of $X$, let $r_p$ denote the corresponding entry of $r^X_p$, and let $\mathcal F_{p-1}$ be the history of the slices of levels below $p$ (formally, the $\sigma$-algebra they generate).
Under the stochastic-rounding assumption~\cite{connolly2021,elarar2023,croci2022},
\begin{equation}
\Expect[r_p\mid\mathcal F_{p-1}]=0,
\qquad
\Expect[r_p^2\mid\mathcal F_{p-1}]
=h_p^2f_p(1-f_p),
\end{equation}
where $h_p$ is the quantization step of level $p$ and $f_p\in[0,1)$ is the fractional part of $r_{p-1}/h_p$.

The truncation error $T_k(X,Y):=XY-\Sprod{k}{X}{Y}$ of the triangular product has an exact decomposition into slicing residuals, which, unlike the omitted slice products themselves, are conditionally centered.

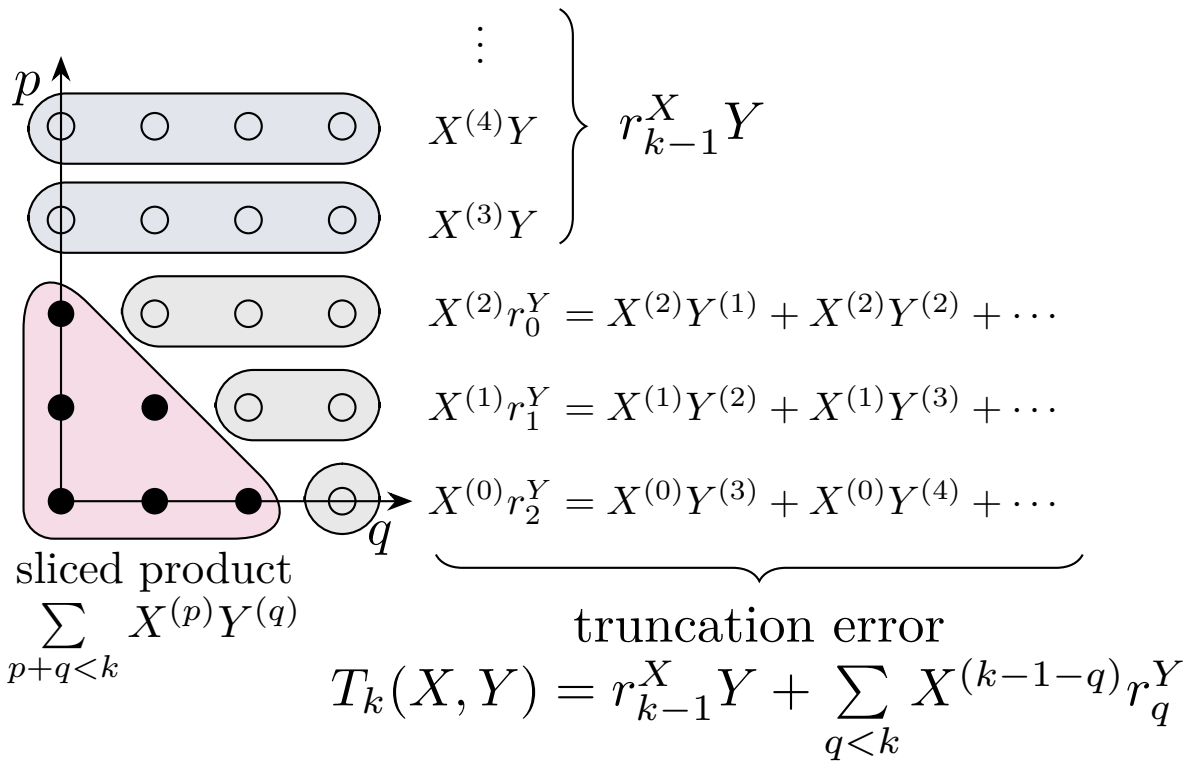
\begin{figure}[tbp]
\centering
\begin{tikzpicture}[>=Stealth, font=\small]
\begin{scope}[x=0.62cm,y=0.62cm]

\draw[fill=darkpink!15, shift={(-0.4,-0.4)}] (0,0) [rounded corners=6mm] -- (0,3.2) [rounded corners=6mm] -- (3.2,0) [rounded corners=2mm] -- cycle;

\draw[fill=navy!12, shift={(-0.35,0.6)}] (0,3) [rounded corners=2.5mm] rectangle (3.75,3.75);
\draw[fill=navy!12, shift={(-0.35,-0.35)}] (0,3) [rounded corners=2.5mm] rectangle (3.75,3.75);
\draw[fill=gray!18, shift={(-0.35,-1.35)}] (1,3) [rounded corners=2.5mm] rectangle (3.75,3.75);
\draw[fill=gray!18, shift={(-0.35,-2.35)}] (2,3) [rounded corners=2.5mm] rectangle (3.75,3.75);
\draw[fill=gray!18, shift={(-0.35,-3.35)}] (2.95,3) [rounded corners=2.5mm] rectangle (3.75,3.75);

\draw[->] (0,0) -- (3.75,0) node[below,shift={(-0.35,0)}] {$q$};
\draw[->] (0,0) -- (0,4.75) node[left,shift={(0,-0.35)}] {$p$};

\foreach \q in {0,...,3}{
  \foreach \p in {0,...,4}{
    \pgfmathtruncatemacro{\s}{\p+\q}
    \ifnum\s<3
      \fill (\q,\p) circle (2.5pt);
    \else
      \draw[] (\q,\p) circle (2.5pt);
    \fi
  }
}

\node[align=center,anchor=north, scale=0.85] at (1, -0.35) {sliced product\\$\sum\limits_{p+q<k}X^{(p)}Y^{(q)}$};

\node[anchor=west, scale=0.75] at (4.25, 5) {$\vdots$};
\node[anchor=west, scale=0.75] at (3.75, 4) {$X^{(4)}Y$};
\node[anchor=west, scale=0.75] at (3.75, 3) {$X^{(3)}Y$};
\node[anchor=west, scale=0.75] at (3.75, 2) {$X^{(2)}r^{Y}_0=X^{(2)}Y^{(1)}+X^{(2)}Y^{(2)}+\cdots$};
\node[anchor=west, scale=0.75] at (3.75, 1) {$X^{(1)}r^{Y}_1=X^{(1)}Y^{(2)}+X^{(1)}Y^{(3)}+\cdots$};
\node[anchor=west, scale=0.75] at (3.75, 0) {$X^{(0)}r^{Y}_2=X^{(0)}Y^{(3)}+X^{(0)}Y^{(4)}+\cdots$};

\draw [decorate,decoration={brace,amplitude=5pt,mirror,raise=4ex}]
  (4.25,2.75) -- (4.25,5.25) node[midway,xshift=4em] {$r^{X}_{k-1}Y$};

\draw [decorate,decoration={brace,amplitude=5pt,mirror,raise=4ex}]
  (4,0.5) -- (10.9,0.5) node[align=center,midway,yshift=-4em]{truncation error\\$T_{k}(X,Y)=r^X_{k-1}Y+\sum\limits_{q<k}X^{(k-1-q)}r^Y_{q}$};

\end{scope}
\end{tikzpicture}
\caption{The triangular sliced product and its truncation error for $k=3$.
Filled circles are the slice pairs that the product retains.
Each row of omitted pairs is one term of~Eq.~\eqref{eq:trunc-doob}, either a slice of $X$ times a residual of $Y$ ($p<k$) or the residual of $X$ times $Y$ ($p\ge k$).
Under SR each term has zero conditional mean.}
\label{fig:truncation}
\end{figure}

Expanding $X=\sum_{p<k}X^{(p)}+r^X_{k-1}$ and, for each retained slice $X^{(p)}$, expanding $Y$ through level $k-1-p$ gives the triangular residual identity
\begin{equation}
\label{eq:trunc-doob}
T_k(X,Y)
=r^X_{k-1}Y+
\sum_{q=0}^{k-1}X^{(k-1-q)}r^Y_q,
\end{equation}
which Fig.~\ref{fig:truncation} shows for $k=3$.
If the operand $Y$ is fixed before any level of $X$ is drawn, and the filtration reveals all levels of $X$ before the levels of $Y$, each residual multiplies a quantity fixed by the levels revealed before it, so the terms $r^X_{k-1}Y$ and $X^{(k-1-q)}r^Y_q$ are martingale differences, that is, each has zero conditional mean given the history before it.

\textit{Rounding mode.} The identity~\eqref{eq:trunc-doob} also holds under RN, as do Eqs.~\eqref{eq:local-residual} and~\eqref{eq:global-residual}; only the probability bound below depends on the rounding mode.
Its sole probabilistic requirement is the stochastic-rounding assumption above, that each rounding error have zero mean conditionally on the preceding computation, without independence.
Probabilistic analyses of RN arithmetic, including those of mixed-precision algorithms~\cite{highammary2022}, model its rounding errors as independent random variables with mean zero~\cite{higham2019prob}, which implies this requirement; the accuracy target of Eq.~\eqref{eq:target} relies on the same model.
Under SR the requirement holds exactly rather than as a model~\cite{connolly2021}, so we state the analysis for SR and treat its conclusion for RN as the prediction of the standard model.
RN errors are deterministic, and on structured data they can be correlated or of one sign, where the model can fail.
Section~\ref{subsec:certify} tests the prediction on $222$ paired factorizations and finds no case in which the SR factorization satisfies $\norm{E}_2<1/2$ and the RN factorization does not.

\subsection{Probabilistic Bound on the Propagated Error}
\label{subsec:certify-theory}
\textit{Informal statement.} If the sum of the second moments of the slicing errors after propagation through $A^{-1}$ is $V$, then with probability at least $1-\delta$
\begin{equation}
\label{eq:freedman-simple}
\norm{E}_2
\lesssim
\sqrt{2V\ln(2n/\delta)},
\end{equation}
and a sufficient depth is the smallest one for which this quantity is safely below the contraction threshold $1/2$.

\textit{Martingale increments.} Index by $\nu$ the individual scalar stochastic roundings of the factorization, in the order in which they are generated, and let $\mathcal F_\nu$ be the history of the first $\nu$ of them.
Let $\xi_\nu$ be the corresponding residual entry minus its conditional mean; any nonzero conditional mean is assigned to $R^{\rm rem}$ below.
Each draw perturbs a single row or column of a sliced product, so after embedding in the global residual and propagation through $A^{-1}$ its contribution is the rank-one increment
\begin{equation}
D_\nu=\xi_\nu c_\nu d_\nu^\top,
\end{equation}
where $c_\nu$ and $d_\nu$ are determined by the position of the draw in the factorization, and $c_\nu$ includes the propagation through $A^{-1}$.
By~Eq.~\eqref{eq:trunc-doob}, $\xi_\nu$ enters the step-$\ell$ local residual as $\xi_\nu a_\nu\tilde d_\nu^\top$, where, for a residual of $X$, $a_\nu$ is the coordinate vector of its row and $\tilde d_\nu^\top$ the row of $Y$ that it multiplies, and, for a residual of $Y$, $a_\nu$ is the column of the slice of $X$ that multiplies it and $\tilde d_\nu$ the coordinate vector of its column.
Then $d_\nu$ is the embedding of $\tilde d_\nu$ into $\mathbb R^n$, and for a trailing-update contribution, $c_\nu=A^{-1}P_{\le\ell}^\top\iota_\ell a_\nu$.
For a block-row contribution, the $12$ block of~Eq.~\eqref{eq:local-residual} gives
$c_\nu=A^{-1}P_{\le\ell}^\top\iota^{12}_\ell(\Lhat_{11}a_\nu)$, where $\iota^{12}_\ell$ embeds a vector into the block-row positions of step $\ell$.
The pivots in $P_{\le\ell}$ are chosen before the slicing at step $\ell$, and the slices of $X$ are drawn before the residuals of $Y$, so $c_\nu$ and $d_\nu$ are fixed by the preceding computation ($\mathcal F_{\nu-1}$-measurable).
The block-row random variables are exposed before the trailing-update random variables, so the computed $\Uhat_{12}$ is fixed when the trailing-update increments are generated.

\textit{Second moment and thresholds.} Let $Z:=E-A^{-1}R^{\rm rem}=\sum_\nu D_\nu$, where $R^{\rm rem}$ contains storage-precision error, reconstruction error, the conditional means of the roundings, and all other non-centered terms, and define the Frobenius second moment
\begin{equation}
\label{eq:vf}
V_F:=
\sum_\nu
\Expect[\xi_\nu^2\mid\mathcal F_{\nu-1}]
\norm{c_\nu}_2^2\norm{d_\nu}_2^2.
\end{equation}
Under the stochastic-rounding assumption the increments are conditionally centered, so $Z$ is a matrix martingale whose increments are orthogonal in expectation under the Frobenius inner product, and
\begin{equation}
\label{eq:second-moment}
\Expect\norm{Z}_F^2=\sum_\nu\Expect\norm{D_\nu}_F^2=\Expect V_F.
\end{equation}
Let
\begin{equation}
b_{\max}:=\max_\nu h_\nu\norm{c_\nu}_2\norm{d_\nu}_2,
\qquad
\etarem:=\norm{A^{-1}R^{\rm rem}}_2,
\end{equation}
where $h_\nu$ is the quantization step of draw $\nu$, fixed from already computed residuals before the draw.
Here $V_F$ is the accumulated variance of the propagated slicing errors, $b_{\max}$ the largest single propagated contribution, and $\etarem$ the non-centered remainder.
Under the stochastic-rounding assumption, $\abs{\xi_\nu}\le h_\nu$, so $\norm{D_\nu}_2\le h_\nu\norm{c_\nu}_2\norm{d_\nu}_2$, a bound known before the draw.
Set $\Ldelta:=\ln(2n/\delta)$ for a failure probability $\delta\in(0,1)$, and for deterministic thresholds $\bar v,\bar b,\bar\eta>0$ define
\begin{equation}
\tau_\delta(\bar v,\bar b):=
\frac{\bar b\Ldelta}{3}
+\sqrt{\left(\frac{\bar b\Ldelta}{3}\right)^2+2\bar v\Ldelta}.
\end{equation}

\begin{theorem}[Stochastic bound for the propagated error]
\label{thm:sr}
Under the stochastic-rounding assumption, for every $\delta\in(0,1)$,
\begin{equation}
\label{eq:freedman-bound}
\Pr\!\left(
\begin{aligned}
&\norm{E}_2\ge \bar\eta+\tau_\delta(\bar v,\bar b),\\
&V_F\le\bar v,\;b_{\max}\le\bar b,\;\etarem\le\bar\eta
\end{aligned}
\right)\le\delta.
\end{equation}
\end{theorem}
\begin{proof}
Under the self-adjoint dilation~\cite{tropp2011freedman}, $Z$ becomes a symmetric martingale of dimension $2n$ whose increments have norm at most $h_\nu\norm{c_\nu}_2\norm{d_\nu}_2$ and whose predictable quadratic variation is bounded in operator norm by $V_F$, since $\Expect[D_\nu D_\nu^\top\mid\mathcal F_{\nu-1}]=\Expect[\xi_\nu^2\mid\mathcal F_{\nu-1}]\norm{d_\nu}_2^2c_\nu c_\nu^\top$, and symmetrically for $D_\nu^\top D_\nu$.
Stopping it before the first increment that would violate $b_{\max}\le\bar b$ or $V_F\le\bar v$ leaves it equal to $Z$ on that event, where the matrix Freedman inequality~\cite{tropp2011freedman} bounds the probability of $\norm{Z}_2\ge\tau$ by $2n\exp(-\tau^2/(2(\bar v+\bar b\tau/3)))$.
This equals $\delta$ at $\tau=\tau_\delta(\bar v,\bar b)$, and $\norm{E}_2\le\norm{Z}_2+\etarem$ gives~Eq.~\eqref{eq:freedman-bound}.
\end{proof}

\textit{Sufficient-depth criterion.} If $\bar v$, $\bar b$, and $\bar\eta$ are deterministic almost-sure upper bounds for $V_F$, $b_{\max}$, and $\etarem$ that satisfy
\begin{equation}
\label{eq:alpha-cond}
\alpha:=\bar\eta+\tau_\delta(\bar v,\bar b)<\frac12,
\end{equation}
then the theorem gives $\norm{E}_2<\alpha$ with probability at least $1-\delta$.
We call~Eq.~\eqref{eq:alpha-cond} the sufficient-depth criterion.
As noted after Eq.~\eqref{eq:intro-M}, $\norm{M}_2\le\omega:=\alpha/(1-\alpha)<1$, so the error of stationary refinement is multiplied by at most $\omega$ per step.
Since $(1-z)^m$ is an admissible GMRES residual polynomial~\cite{saad2003}, GMRES($m$), restarted every $m$ steps, contracts by at most $\omega^m$ per cycle for every $m$.

\section{QLU-IR Algorithm}
\label{sec:solver}
The theorem, the depth estimate and the acceptance test each relate the depth $k$ to the propagated error $E$ and the iteration matrix $M$, using successively less information.
The theorem uses the second moments of the slicing errors, the depth estimate replaces them by the nominal entrywise scale $2^{-kt}$, and the acceptance test measures the contraction of $M$ from the corrections of refinement.

\textit{Depth testing.} In exact arithmetic, stationary refinement from a depth converges for every initial error exactly when $\rho(M)<1$ (Sec.~\ref{sec:analysis}), that is, since the eigenvalues of $M$ are $\lambda/(\lambda-1)$ for the eigenvalues $\lambda$ of $E$, when every eigenvalue of $E$ has real part below $1/2$.
QLU-IR (Algorithm~\ref{alg:qlu}) therefore runs refinement from each depth, also checks that the solve reaches the target accuracy, and increases the depth until one is accepted.
The corrections satisfy $\delta x_i=M\delta x_{i-1}$, so their ratios show that contraction directly, at no additional cost.

\textit{Initial depth.} Each test costs a factorization, and when refinement does not converge its ratios do not show how far the depth is from sufficient, since $\lambda/(\lambda-1)$ tends to $1$ as $\abs{\lambda}$ grows.
The initial depth is therefore taken from an entrywise bound on $\norm{E}_\infty$ that assumes the nominal slice accuracy and requires only an estimate of the condition number (Sec.~\ref{subsec:estimate}).
The depth estimate is the smallest depth at which this bound does not exceed one.
Since $\rho(M)$ is far smaller than $\norm{E}_2$ when $E$ is far from normal, refinement often converges below the depth estimate, by about one slice level in the offline study (Sec.~\ref{subsec:certify}) and by two on the hardest timed problems (Sec.~\ref{subsec:apost}).
The search therefore starts two levels below the depth estimate.

\textit{Depth increments.} By~Eq.~\eqref{eq:trunc-doob}, the truncation error at depth $k$ consists of slicing residuals of level $k-1$ and below, so each further level shrinks every term by a factor of about $2^t$.
In our experiments each level reduces $\rho(E)$ by about $220\times$ (Sec.~\ref{subsec:depth-error}), so once $E$ is small, an additional level gives a comparable reduction in the asymptotic contraction factor of refinement.
The depth is raised one level at a time and never lowered, since an extra level costs time whereas an insufficient depth would return an inaccurate solution.
Each factorization uses the block-row depth $k_B=k_T+2$.
With this depth, slicing only the correction (Sec.~\ref{subsec:blockrow}) gives the same convergence outcome as the conventional triangular block-row solve in every tested configuration, which $k_B=k_T$ does not.

\begin{algorithm}[t]
\caption{Depth selection in QLU-IR}
\label{alg:qlu}
\begin{algorithmic}[1]
\STATE Factorize at depth $1$, estimate $\cond(A)$ through this factorization, and set $\kest$ by~Eq.~\eqref{eq:skeel}
\STATE $k\gets\max(1,\kest-2)$
\WHILE{$k\le8$}
\STATE Factorize with $k_T=k$ and $k_B=k+2$ (reuse the depth-1 factors if $k=1$)
\STATE Run stationary refinement; reject $k$ on divergence, or if two consecutive $\widehat\rho_i\ge0.5$ with $i\ge3$ occur while $\eta>\varepsilon_b$
\IF{$k$ is not rejected, $\eta\le\varepsilon_b$, and either $\max_i\widehat\rho_i\ge1$ or $\mathrm{median}_i\,\widehat\rho_i<0.5$}
\STATE Estimate $\widehat c\approx\cond(A,x)$ through this factorization
\IF{the estimate converges, $\varepsilon_f\le1/2$, and $\norm{\delta x_i}_\infty/\norm{x_i}_\infty\le\varepsilon_f$}
\RETURN $x_i$
\ENDIF
\ENDIF
\STATE $k\gets k+1$
\ENDWHILE
\STATE Report that no depth was accepted
\end{algorithmic}
\end{algorithm}

\subsection{Depth Estimate}
\label{subsec:estimate}
If each entry of $R$ is at most $2^{-kt}$ times the corresponding entry of $\abs{A}$, with the nominal $t=\log_2254$, then $\abs{E}\le2^{-kt}\abs{A^{-1}}\abs{A}$ entrywise and $\norm{E}_\infty\le2^{-kt}\cond(A)$, where $\cond(A):=\norm{\abs{A^{-1}}\abs{A}}_\infty$ is Skeel's condition number~\cite{higham2002asna}.
The depth estimate is the smallest depth at which this bound does not exceed one,
\begin{equation}
\label{eq:skeel}
\kest=\left\lceil\frac{\log_2\cond(A)}{t}\right\rceil,
\end{equation}
the analogue of the classical condition $\kappa(A)u_f\lesssim1$.
The residual of a sliced factorization also depends on element growth, so~Eq.~\eqref{eq:skeel} is only approximate.
QLU-IR evaluates it with a Hager estimate of $\cond(A)$~\cite{hager1984,higham2002asna} obtained through a depth-1 QLU factorization.

\subsection{Acceptance Criteria and Termination}
\label{subsec:acceptance}
From stationary refinement, Algorithm~\ref{alg:qlu} uses the correction ratios $\widehat\rho_i=\norm{\delta x_i}_\infty/\norm{\delta x_{i-1}}_\infty$, the normwise backward error $\eta$ of the iterate $x_i$, and the last relative correction $\norm{\delta x_i}_\infty/\norm{x_i}_\infty$, which approximates the forward error once refinement has converged.
The ratios approach $\rho(M)$ only asymptotically, so they are used as indicators of contraction and not as estimates of $\rho(M)$.
A converged iterate whose ratios remain in $[0.5,1)$ is rejected, because its last correction then understates the remaining error by up to $\rho/(1-\rho)$.
A ratio of at least $1$ means that the corrections have stopped decreasing, either because the iterate has reached its limiting accuracy or because refinement stagnates, and the forward-error condition distinguishes the two.
The thresholds are $\varepsilon_b:=8\cdot\max(1,\sqrt n/64)\,u_r$ for the backward error and $\varepsilon_f:=10\cdot\max(1,\sqrt n/64)(\widehat c\,u_r+u)$ for the last relative correction, where $\widehat c$ is a Hager estimate of the condition number of the solution, $\cond(A,x):=\norm{\abs{A^{-1}}\abs{A}\abs{x}}_\infty/\norm{x}_\infty$, computed through the factorization under test with one refined solve.
Since $\widehat c$ is computed through the factorization under test, it can be overestimated when the depth is insufficient; a depth with $\varepsilon_f>1/2$, which would admit a solution with no correct bit, is therefore rejected (Sec.~\ref{subsec:apost}).

Refinement stops when the relative correction falls below $4u$ or is predicted to~\cite{demmel2006}, on stagnation, or after 60 iterations.
The search stops at depth 8, one level above storage precision.
If no depth has been accepted, QLU-IR reports failure, and the caller falls back to FP64 as it does after a failed hardware-precision attempt.

\textit{Relation to analysis.} The theorem is not practical for selecting the depth at run time; rather, it derives a sufficient factorization accuracy from the sliced arithmetic itself, instead of assuming an abstract factorization-error parameter, and thereby explains why depths well below storage precision can suffice for refinement.
The identities~\eqref{eq:local-residual}, \eqref{eq:global-residual} and~\eqref{eq:trunc-doob} are exact and hold for either rounding mode.
The probability bound is proved for SR, and its conclusion carries over to RN in our experiments, since in every paired case in which the SR factorization satisfies the norm condition, so does the RN factorization.
Evaluating the criterion requires $A^{-1}$ and every quantization step, so it is done offline (Sec.~\ref{subsec:certify}).
The acceptance thresholds and the initial offset of two levels are heuristic, and the acceptance test is not a guarantee.

\section{Evaluation}
\label{sec:results}

\begin{figure}[tbp]
\centering
\pgfplotslegendfromname{regimelegend}\par\vspace{-0.25em}

\begin{subfigure}[t]{0.323\textwidth}
\centering
\begin{tikzpicture}
\begin{axis}[
  qlu axis,
  ymode=log, ymin=0.2, ymax=40,
  ytick={0.3,1,3,10,30}, yticklabels={0.3,1,3,10,30},
  width=\linewidth,
  height=1.8in,
  xmode=log, xmin=2.5e9, xmax=4e15,
  xtick={1e10,1e12,1e14},
  xlabel={Condition number $\kappa$},
  ylabel={Time to solution (s)},
]
\fill[gray!15, draw=none] (axis cs:3.162e13,0.2) rectangle (axis cs:3.162e15,40);
\addplot[qlu dir, domain=2.5e9:4e15, samples=2] {22.76};
\addplot[qlu emu] coordinates {(1e10,18.92) (1e12,18.90) (1e13,18.91) (1e14,18.96)};
\addplot[qlu ir pass] coordinates {(1e10,0.670) (1e12,0.6875) (1e13,0.4518)};
\addplot[qlu ir transition, forget plot] coordinates {(1e13,0.4518) (1e14,23.07) (1e15,23.38)};
\addplot[qlu ir fallback] coordinates {(1e14,23.07) (1e15,23.38)};
\addplot[qlu fixed] coordinates {(1e10,1.312) (1e12,1.766) (1e13,1.802) (1e14,2.550) (1e15,3.560)};
\addplot[qlu selected] coordinates {(1e10,2.654) (1e12,3.447) (1e13,6.981) (1e14,3.467) (1e15,7.090)};
\end{axis}
\end{tikzpicture}
\caption{Clustered.}
\label{fig:regime-clustered}
\end{subfigure}\hfill
\begin{subfigure}[t]{0.323\textwidth}
\centering
\begin{tikzpicture}
\begin{axis}[
  qlu axis,
  ymode=log, ymin=0.2, ymax=40,
  ytick={0.3,1,3,10,30}, yticklabels={0.3,1,3,10,30},
  width=\linewidth,
  height=1.8in,
  xmode=log, xmin=2.5e7, xmax=4e13,
  xtick={1e8,1e10,1e12},
  xlabel={Condition number $\kappa$},
  yticklabels={}, ylabel={},
]
\fill[gray!15, draw=none] (axis cs:3.162e11,0.2) rectangle (axis cs:3.162e13,40);
\addplot[qlu dir, domain=2.5e7:4e13, samples=2] {22.76};
\addplot[qlu emu] coordinates {(1e8,13.28) (1e10,14.96) (1e12,14.75) (1e13,14.78)};
\addplot[qlu ir pass] coordinates {(1e8,0.6591) (1e10,0.6756) (1e11,0.7169)};
\addplot[qlu ir transition, forget plot] coordinates {(1e11,0.7169) (1e12,23.08) (1e13,23.07)};
\addplot[qlu ir fallback] coordinates {(1e12,23.08) (1e13,23.07)};
\addplot[qlu fixed] coordinates {(1e8,1.781) (1e10,1.803) (1e12,2.559) (1e13,2.558)};
\addplot[qlu selected] coordinates {(1e8,2.714) (1e10,3.469) (1e11,3.484) (1e12,3.496) (1e13,3.501)};
\end{axis}
\end{tikzpicture}
\caption{Log-uniform.}
\label{fig:regime-loguniform}
\end{subfigure}\hfill
\begin{subfigure}[t]{0.323\textwidth}
\centering
\begin{tikzpicture}
\begin{axis}[
  qlu axis,
  ymode=log, ymin=0.2, ymax=40,
  ytick={0.3,1,3,10,30}, yticklabels={0.3,1,3,10,30},
  width=\linewidth,
  height=1.8in,
  xmin=0.0054, xmax=0.0146,
  xtick={0.006,0.008,0.010,0.012,0.014},
  xticklabels={0.006,0.008,0.010,0.012,0.014},
  scaled x ticks=false,
  xlabel={Shape parameter $c$},
  yticklabels={}, ylabel={},
  legend to name=regimelegend,
  legend columns=4,
  legend style={qlu legend},
]
\fill[gray!15, draw=none] (axis cs:0.0075,0.2) rectangle (axis cs:0.0146,40);
\addplot[qlu dir, domain=0.0054:0.0146, samples=2] {22.78};
\addlegendentry{cu-Dir}
\addplot[qlu emu] coordinates {(0.006,22.40) (0.007,22.27) (0.008,22.21) (0.010,21.87) (0.011,21.68) (0.012,21.57) (0.014,21.35)};
\addlegendentry{cu-Emu}
\addplot[qlu ir pass] coordinates {(0.006,0.748) (0.007,0.898)};
\addlegendentry{cu-IR, passing}
\addplot[qlu ir transition, forget plot] coordinates {(0.007,0.898) (0.008,23.74) (0.010,23.74) (0.011,23.75) (0.012,23.74) (0.014,23.74)};
\addplot[qlu ir fallback] coordinates {(0.008,23.74) (0.010,23.74) (0.011,23.75) (0.012,23.74) (0.014,23.74)};
\addlegendentry{cu-IR, FP64 fallback}
\addplot[qlu fixed] coordinates {(0.006,2.365) (0.007,2.777) (0.008,2.597) (0.010,2.598) (0.011,2.600) (0.012,2.615) (0.014,3.587)};
\addlegendentry{QLU, shallowest passing depth}
\addplot[qlu selected] coordinates {(0.006,5.259) (0.007,8.778) (0.008,3.602) (0.010,3.590) (0.011,3.581) (0.012,3.622) (0.014,7.113)};
\addlegendentry{QLU-IR}
\addlegendimage{legend image code/.code={\fill[gray!15] (0cm,-0.1cm) rectangle (0.4cm,0.12cm);}}
\addlegendentry{all cu-IR modes fail}
\end{axis}
\end{tikzpicture}
\caption{Collocation.}
\label{fig:regime-collocation}
\end{subfigure}
\caption{Time to solution on the B300 at $n=32768$, with one right-hand side, against the condition number for two spectral families and against the shape parameter $c$ for the collocation matrices.
Filled cu-IR markers give the fastest mode that meets the target among those run; open markers give the FP64 fallback.
The dashed curve is fixed-depth refinement at the shallowest depth that meets the target, without selection cost.
Hardware-precision refinement is fastest wherever it converges; in the shaded regions QLU-IR is $3.2$--$6.6\times$ faster than cu-Dir and $3.0$--$6.2\times$ faster than cu-Emu.}
\label{fig:regime}

\end{figure}
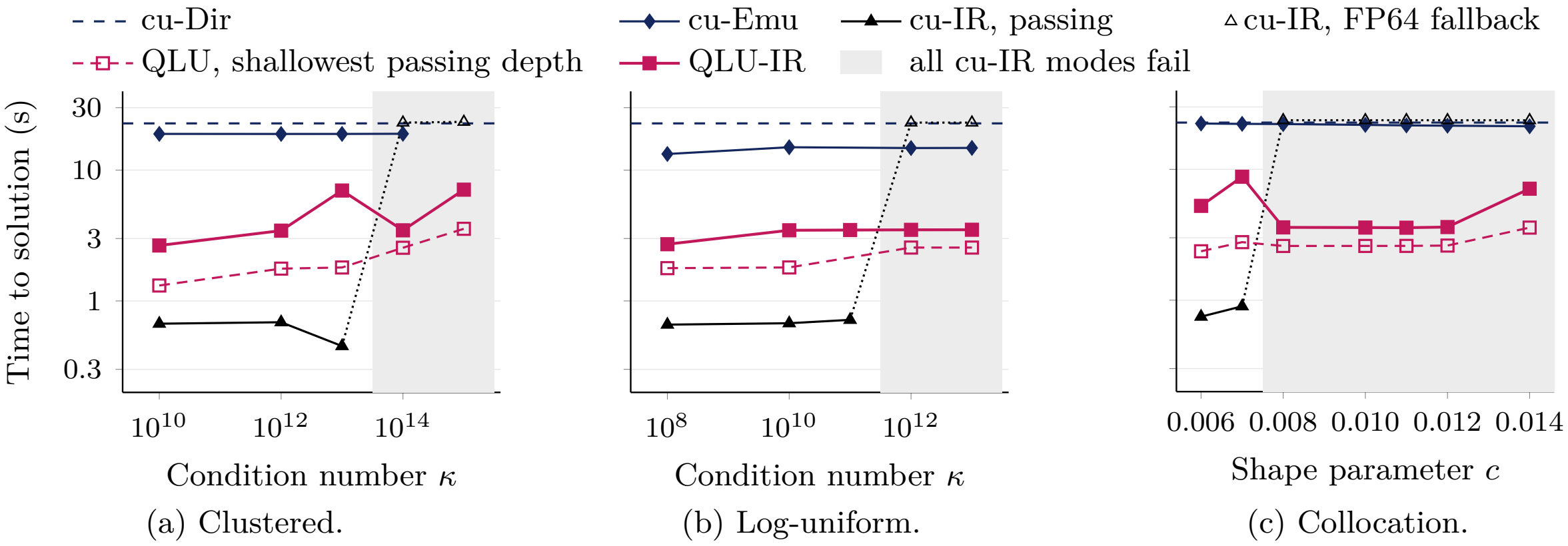
We first identify problems on which hardware-precision refinement fails and an FP64 fallback is required (Sec.~\ref{subsec:range}), measure the time saved there by an intermediate depth (Secs.~\ref{subsec:perf} and~\ref{subsec:further}), and determine how much accuracy beyond FP32 these problems require (Sec.~\ref{subsec:depth-error}).
We then evaluate whether QLU-IR finds a sufficient depth without prior knowledge of it (Sec.~\ref{subsec:apost}) and compare the depths given by the analysis with those at which refinement converges (Sec.~\ref{subsec:certify}).

\subsection{Experimental Setup}
\label{sec:eval}
\textit{Test matrices.}
The numerical study at $n=2048$ uses synthetic matrices with clustered, arithmetic and log-uniform spectra, row-graded and shifted-random matrices, and five SuiteSparse matrices stored densely, heart3, nasa2910, psmigr\_1, raefsky2 and exdata\_1, with 2-norm condition numbers from $4\times10^3$ to $10^{12}$.
The three spectral families have the form $H\,\mathrm{diag}(\sigma)\,H'$ with Householder products $H,H'$.
The clustered family has $\sigma=(1,\pm\kappa^{-1},\ldots)$ and the arithmetic family has $\sigma$ spaced linearly from $1$ to $\kappa^{-1}$, both with alternating signs and $H'=H^\top$; the log-uniform family has $\sigma_i=\kappa^{-i/(n-1)}$ and independent $H'$.
The diagonally dominant matrix is $A=U+nI$, with entries of $U$ uniform in $[-1,1)$.

The timed experiments use the three spectral families at $\kappa$ from $10^2$ to $10^{14}$ ($10^{15}$ on the clustered family) and the diagonally dominant matrix.
They also use two families generated from formulas at $n=32768$.
The radial-basis collocation matrices discretize a Poisson problem on the unit square by unsymmetric multiquadric collocation~\cite{kansa1990} on Halton points, with shape parameter $c$ from $0.006$ to $0.014$.
The gravity matrices discretize a first-kind integral equation with kernel $d\,(d^2+(s-t)^2)^{-3/2}$, $d=0.05$, by the midpoint rule (cf.~\cite{hansen1994}), with a Lavrentiev-type shift of $\mu$ times the largest entry.

\textit{Baselines.} The three cuSOLVER baselines are the native FP64 direct solver (cu-Dir), the FP64-emulated direct solver (cu-Emu), which uses Ozaki-scheme emulation on INT8 tensor cores with its default mantissa control, set for FP64 accuracy, and vendor refinement (cu-IR).
cu-IR runs in all of its hardware-precision modes and factorization precisions, with its default iteration cap and tolerance.
Fixed-depth refinement denotes refinement from a QLU factorization of prescribed depth, without depth selection.

\textit{Accuracy target.}
Each problem is a single matrix with a known solution $x_{\rm true}$, whose entries are uniform in $(-1,1)$ (all ones in the depth-rule study at $n=2048$), and $b=Ax_{\rm true}$.
Forward errors are measured in the $\infty$-norm against the target
\begin{equation}
\label{eq:target}
10\cdot\max\!\left(1,\frac{\sqrt n}{64}\right)\bigl(\cond(A,x)\,u_r+u\bigr),
\end{equation}
with $u=u_r=2^{-49}$.
This is the limiting accuracy of refinement~\cite{carson2018}, scaled by $\max(1,\sqrt n/64)$ for the $\sqrt n$ growth of rounding errors in the residual~\cite{higham2019prob,connolly2021}.
The factor $10$ is close to the smallest that a DF32 solution meets, since the largest ratio of forward error to target in the timed B300 runs is $0.62$.
Problems whose target exceeds $1/2$, for which a solution need not have a correct bit, are excluded.

\textit{Convergence criterion.} A run is converged when it meets~Eq.~\eqref{eq:target} within 60 iterations without diverging and its normwise backward error is at most $\varepsilon_b$.
Every method is judged after the run by this criterion against the reference solution, not by its reported status, and for cu-IR we report the fastest mode that meets it.
Of the $55$ cu-IR solves on the B300 that report convergence at the default tolerance, $13$ miss the target, twelve of them by a factor of $35$ or more.
cu-Dir and cu-Emu meet the target on every problem in Table~\ref{tab:perf}.

\textit{Hardware and timing.} Timings are measured on NVIDIA B200, B300 and RTX 5090 GPUs.
Numerical results are also obtained on an NVIDIA H100 NVL.
All builds use CUDA 13.3, with our own fused INT8 tensor-core kernels for the trailing update and cuBLAS for the other integer products.
Reported times are GPU execution times, medians of three repeats after a discarded warm-up, or one repeat for the slowest baselines.
QLU-IR times are end to end and include the depth-1 factorization, the condition estimate, every rejected factorization and the forward-error estimates.

\subsection{Limits of Hardware-Precision Refinement}
\label{subsec:range}

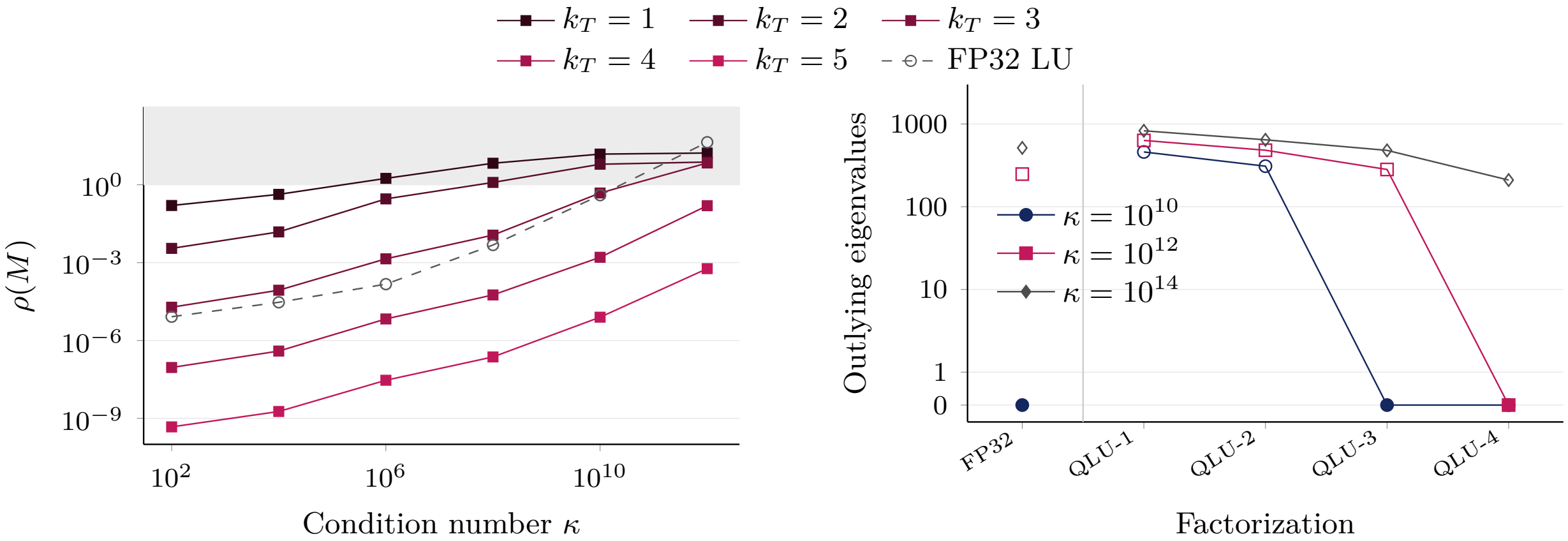
\begin{figure}[tbp]
\centering
\pgfplotslegendfromname{ladderlegend}\par\vspace{-0.2em}

\begin{subfigure}[t]{0.47\columnwidth}
\centering
\begin{tikzpicture}
\begin{axis}[
  qlu axis,
  width=\linewidth,
  height=2.0in,
  xmode=log, ymode=log,
  xmin=3e1, xmax=4e12, ymin=1e-10, ymax=1e3,
  xtick={1e2,1e6,1e10}, ytick={1e-9,1e-6,1e-3,1},
  xlabel={Condition number $\kappa$}, ylabel={$\rho(M)$},
  legend to name=ladderlegend, legend columns=3, legend style={qlu legend},
]
\fill[gray!15] (axis cs:3e1,1) rectangle (axis cs:4e12,1e3);
\addplot[darkpink!25!black, mark=square*, mark size=1.4pt] coordinates {(100,1.591e-1) (1e4,4.274e-1) (1e6,1.765) (1e8,6.763) (1e10,15.21) (1e12,16.72)};
\addlegendentry{$k_T=1$}
\addplot[darkpink!45!black, mark=square*, mark size=1.4pt] coordinates {(100,3.545e-3) (1e4,1.528e-2) (1e6,2.858e-1) (1e8,1.232) (1e10,6.192) (1e12,7.523)};
\addlegendentry{$k_T=2$}
\addplot[darkpink!65!black, mark=square*, mark size=1.4pt] coordinates {(100,1.916e-5) (1e4,8.663e-5) (1e6,1.404e-3) (1e8,1.150e-2) (1e10,4.821e-1) (1e12,6.932)};
\addlegendentry{$k_T=3$}
\addplot[darkpink!85!black, mark=square*, mark size=1.4pt] coordinates {(100,9.141e-8) (1e4,3.924e-7) (1e6,6.777e-6) (1e8,5.703e-5) (1e10,1.609e-3) (1e12,1.565e-1)};
\addlegendentry{$k_T=4$}
\addplot[darkpink, mark=square*, mark size=1.4pt] coordinates {(100,4.704e-10) (1e4,1.843e-9) (1e6,2.945e-8) (1e8,2.332e-7) (1e10,7.922e-6) (1e12,5.870e-4)};
\addlegendentry{$k_T=5$}
\addplot[black!65, dashed, mark=o, mark options={solid,fill=white}, mark size=1.6pt] coordinates {(100,8.253e-6) (1e4,2.968e-5) (1e6,1.485e-4) (1e8,4.783e-3) (1e10,3.980e-1) (1e12,43.57)};
\addlegendentry{FP32 LU}
\end{axis}
\end{tikzpicture}
\caption{Spectral radius.}
\label{fig:ladder-rho}
\end{subfigure}\hfill
\begin{subfigure}[t]{0.47\columnwidth}
\centering
\begin{tikzpicture}
\begin{axis}[
  qlu axis,
  width=\linewidth,
  height=2.0in,
  ymode=log,
  xmin=-0.45, xmax=4.45, ymin=0.25, ymax=3000,
  xtick={0,1,2,3,4},
  xticklabels={FP32,QLU-1,QLU-2,QLU-3,QLU-4},
  x tick label style={font=\tiny, rotate=32, anchor=east},
  ytick={0.4,1,10,100,1000}, yticklabels={0,1,10,100,1000},
  ylabel={Outlying eigenvalues}, ylabel style={yshift=-2pt},
  xlabel={Factorization},
  legend columns=1,
  legend style={qlu legend, at={(0.03,0.50)}, anchor=west, row sep=-2pt},
]
\draw[black!20] (axis cs:0.5,0.25) -- (axis cs:0.5,3000);
\addplot[navy, no marks, forget plot] coordinates {(1,459) (2,309) (3,0.4) (4,0.4)};
\addplot[navy, only marks, mark=*, mark size=1.8pt, forget plot] coordinates {(0,0.4) (3,0.4) (4,0.4)};
\addplot[navy, only marks, mark=o, mark options={fill=white}, mark size=1.8pt, forget plot] coordinates {(1,459) (2,309)};
\addlegendimage{navy, mark=*, mark size=1.8pt}
\addlegendentry{$\kappa=10^{10}$}
\addplot[darkpink, no marks, forget plot] coordinates {(1,633) (2,482) (3,282) (4,0.4)};
\addplot[darkpink, only marks, mark=square*, mark size=1.8pt, forget plot] coordinates {(4,0.4)};
\addplot[darkpink, only marks, mark=square, mark options={fill=white}, mark size=1.8pt, forget plot] coordinates {(0,248) (1,633) (2,482) (3,282)};
\addlegendimage{darkpink, mark=square*, mark size=1.8pt}
\addlegendentry{$\kappa=10^{12}$}
\addplot[black!70, no marks, forget plot] coordinates {(1,828) (2,644) (3,480) (4,210)};
\addplot[black!70, only marks, mark=diamond, mark options={fill=white}, mark size=1.8pt, forget plot] coordinates {(0,514) (1,828) (2,644) (3,480) (4,210)};
\addlegendimage{black!70, mark=diamond*, mark size=1.8pt}
\addlegendentry{$\kappa=10^{14}$}
\end{axis}
\end{tikzpicture}
\caption{Outlying eigenvalues.}
\label{fig:ladder-eigs}
\end{subfigure}
\caption{Log-uniform family at $n=2048$.
(a)~Spectral radius of $M$ for an FP32 LU
(cuSOLVER) and QLU depths 1 to 5.
(b)~Number of eigenvalues of
$\Ahat^{-1}A$ farther than $1/2$ from $1$ for the same FP32 LU and QLU
depths 1 to 4; a filled marker indicates that unrestarted GMRES reaches a
relative residual of $10^{-10}$ within 200 iterations.}
\label{fig:espectrum}
\end{figure}

\textit{Convergence range.} Fig.~\ref{fig:regime} shows the time to solution of each method on the B300, for the clustered and log-uniform families against the condition number and for the collocation matrices against the shape parameter.
Hardware-precision refinement is the fastest method wherever it converges, so QLU-IR is invoked only after it fails.
GMRES-based refinement extends the range of convergence when the hardware-precision factorization leaves only a few eigenvalues of the preconditioned matrix away from one~\cite{campbell1996gmres}.
On the arithmetic family, which Fig.~\ref{fig:regime} omits, GMRES-based cu-IR converges from an FP16 factorization through $\kappa=10^{12}$, and on the clustered family it converges from a TF32 factorization at $\kappa=10^{13}$.

\textit{Relation to spectra.} The spectra of the preconditioned matrices are consistent with these outcomes (Fig.~\ref{fig:espectrum}).
At $n=2048$, every factorization of the arithmetic family leaves exactly one eigenvalue of $\Ahat^{-1}A$ farther than $1/2$ from $1$.
On the log-uniform family, an FP32 factorization leaves none at $\kappa=10^{10}$, where GMRES converges in 13 iterations, but $248$ at $10^{12}$, where it does not converge within 200; a QLU factorization at $k_T=4$ leaves none, and this depth also suffices at $n=32768$.
In Fig.~\ref{fig:espectrum}(a), the FP32 factorization and depth 3 give nearly the same $\rho(M)$ at every $\kappa$ and both exceed one at $\kappa=10^{12}$, where depth 4 gives $0.16$.
One slice level beyond FP32 accuracy thus restores contraction.

\textit{Failure analysis.} Where a low-precision factorization leaves many such eigenvalues, every tested hardware-precision mode fails.
On the log-uniform problems at $\kappa=10^{12}$ and $10^{13}$ and the clustered problem at $\kappa=10^{14}$, with $n=32768$, every cu-IR mode and factorization precision fails on both the B300 and the RTX 5090, even with the iteration cap raised to 200 and the tolerance set to our backward limit; GMRES from an FP32 factorization then stalls about ten orders of magnitude above the stopping threshold.
On five further instances of each of the three problems, no cu-IR mode meets the target, and QLU-IR solves all fifteen in a median of $3.5$~s and at most $7.0$~s.
On these problems a solver built on hardware-precision refinement must fall back to FP64.

\subsection{Time to Solution}
\label{subsec:perf}

\begin{table}[tbp]
\caption{Time to solution (s) and forward error on the B300 at $n=32768$ on three problems where every cu-IR mode fails.}
\label{tab:perf}
\centering
\small
\setlength{\tabcolsep}{4pt}
\begin{tabular}{@{}lrrrrrrr@{}}
\toprule
& & \multicolumn{4}{c}{Time (s)} & & \\
\cmidrule(lr){3-6}
Problem & Depth & QLU-IR & cu-IR & cu-Dir & cu-Emu & target & fwd/tgt \\
\midrule
log-u.\ $10^{12}$ & 4 & 3.50 & 23.4 & 22.8 & 14.7 & 0.023 & 0.008 \\
log-u.\ $10^{13}$ & 4 & 3.50 & 23.4 & 22.8 & 14.8 & 0.21 & 0.006 \\
clust.\ $10^{14}$ & 4 & 3.47 & 23.4 & 22.8 & 19.0 & 0.0033 & 0.55 \\
\bottomrule
\end{tabular}

\vspace{3pt}\footnotesize The cu-IR time is that of its FP64 fallback.
The last column is the forward error of QLU-IR over the target of Eq.~\eqref{eq:target}.
\end{table}

\textit{Fallback replacement.} On the three problems of Sec.~\ref{subsec:range} where cu-IR falls back to FP64, a solve takes $4.5$~s with QLU-IR as the fallback, against $23.7$~s with the native FP64 fallback and $15.7$--$19.9$~s with cu-Emu.
These times are measured end to end in one process, separately from Table~\ref{tab:perf}, and include a first attempt from an FP32 factorization in plain GMRES mode, whose failure costs about $1.0$~s.

\textit{FP64 comparison.} Table~\ref{tab:perf} gives the time to solution of QLU-IR, including depth selection, and of the baselines of Sec.~\ref{sec:eval} on the same three problems.
Every result in the table meets the target, so all methods are compared at the same required accuracy, and the table gives the target and the forward error of QLU-IR relative to it.
On the B300, QLU-IR solves each problem in $3.47$--$3.50$~s, $6.5$--$6.6\times$ faster than cu-Dir and $4.2$--$5.5\times$ faster than cu-Emu.
On the RTX 5090, whose INT8 throughput is higher, QLU-IR is $1.1$--$2.3\times$ faster than cu-Emu and more than $4\times$ faster than cu-Dir on the same three problems.
On the B200, whose native FP64 throughput is high, FP64 remains the faster fallback, consistent with the cost model of Sec.~\ref{sec:discussion}.

\begin{figure}[tbp]
\centering
\pgfplotslegendfromname{depthlegend}\par\vspace{-0.2em}

\begin{subfigure}[t]{0.48\textwidth}
\centering
\begin{tikzpicture}
\begin{axis}[
  qlu axis,
  ybar, bar width=9pt,
  width=\linewidth,
  height=1.75in,
  ymin=0, ymax=26.5,
  ytick={0,5,10,15,20,25},
  symbolic x coords={cu-Dir,cu-Emu,QLU-3,QLU-4,QLU-5,QLU-7,QLU-IR},
  xtick={cu-Dir,cu-Emu,QLU-3,QLU-4,QLU-5,QLU-7,QLU-IR},
  x tick label style={font=\scriptsize, rotate=30, anchor=east},
  ylabel={Time to solution (s)},
  enlarge x limits=0.10,
]
\addplot[qlu dir bar] coordinates {(cu-Dir,22.76)};
\addplot[qlu emu bar] coordinates {(cu-Emu,18.96)};
\addplot[qlu fail bar] coordinates {(QLU-3,1.732)};
\addplot[qlu pass bar] coordinates {(QLU-4,2.548) (QLU-5,3.568) (QLU-7,6.162)};
\addplot[qlu selection bar] coordinates {(QLU-IR,3.467)};
\addplot[qlu pass bar] coordinates {(QLU-IR,2.548)};
\node[font=\scriptsize\bfseries, anchor=south] at (axis cs:QLU-IR,3.467) {6.6$\times$};
\end{axis}
\end{tikzpicture}
\caption{Clustered, $\kappa=10^{14}$.}
\label{fig:depth-clustered}
\end{subfigure}\hfill
\begin{subfigure}[t]{0.48\textwidth}
\centering
\begin{tikzpicture}
\begin{axis}[
  qlu axis,
  ybar, bar width=9pt,
  width=\linewidth,
  height=1.75in,
  ymin=0, ymax=26.5,
  ytick={0,5,10,15,20,25},
  symbolic x coords={cu-Dir,cu-Emu,QLU-3,QLU-4,QLU-5,QLU-7,QLU-IR},
  xtick={cu-Dir,cu-Emu,QLU-3,QLU-4,QLU-5,QLU-7,QLU-IR},
  x tick label style={font=\scriptsize, rotate=30, anchor=east},
  ylabel={}, enlarge x limits=0.10,
]
\addplot[qlu dir bar] coordinates {(cu-Dir,22.76)};
\addplot[qlu emu bar] coordinates {(cu-Emu,14.75)};
\addplot[qlu fail bar] coordinates {(QLU-3,2.066)};
\addplot[qlu pass bar] coordinates {(QLU-4,2.558) (QLU-5,3.551) (QLU-7,6.149)};
\addplot[qlu selection bar] coordinates {(QLU-IR,3.496)};
\addplot[qlu pass bar] coordinates {(QLU-IR,2.558)};
\node[font=\scriptsize\bfseries, anchor=south] at (axis cs:QLU-IR,3.496) {6.5$\times$};
\end{axis}
\end{tikzpicture}
\caption{Log-uniform, $\kappa=10^{12}$.}
\label{fig:depth-loguniform}
\end{subfigure}

\medskip

\begin{subfigure}[t]{0.48\textwidth}
\centering
\begin{tikzpicture}
\begin{axis}[
  qlu axis,
  ybar, bar width=9pt,
  width=\linewidth,
  height=1.75in,
  ymin=0, ymax=26.5,
  ytick={0,5,10,15,20,25},
  symbolic x coords={cu-Dir,cu-Emu,QLU-3,QLU-4,QLU-5,QLU-7,QLU-IR},
  xtick={cu-Dir,cu-Emu,QLU-3,QLU-4,QLU-5,QLU-7,QLU-IR},
  x tick label style={font=\scriptsize, rotate=30, anchor=east},
  ylabel={Time to solution (s)}, enlarge x limits=0.10,
]
\addplot[qlu dir bar] coordinates {(cu-Dir,22.78)};
\addplot[qlu emu bar] coordinates {(cu-Emu,21.68)};
\addplot[qlu fail bar] coordinates {(QLU-3,1.857)};
\addplot[qlu pass bar] coordinates {(QLU-4,2.600) (QLU-5,3.558) (QLU-7,6.156)};
\addplot[qlu selection bar] coordinates {(QLU-IR,3.581)};
\addplot[qlu pass bar] coordinates {(QLU-IR,2.601)};
\node[font=\scriptsize\bfseries, anchor=south] at (axis cs:QLU-IR,3.581) {6.4$\times$};
\end{axis}
\end{tikzpicture}
\caption{Collocation, $c=0.011$.}
\label{fig:depth-collocation}
\end{subfigure}\hfill
\begin{subfigure}[t]{0.48\textwidth}
\centering
\begin{tikzpicture}
\begin{axis}[
  qlu axis,
  ybar, bar width=9pt,
  width=\linewidth,
  height=1.75in,
  ymin=0, ymax=26.5,
  ytick={0,5,10,15,20,25},
  symbolic x coords={cu-Dir,cu-Emu,QLU-3,QLU-4,QLU-5,QLU-7,QLU-IR},
  xtick={cu-Dir,cu-Emu,QLU-3,QLU-4,QLU-5,QLU-7,QLU-IR},
  x tick label style={font=\scriptsize, rotate=30, anchor=east},
  ylabel={}, enlarge x limits=0.10,
  legend to name=depthlegend,
  legend columns=5,
  legend image code/.code={\draw[#1] (0cm,-0.08cm) rectangle (0.25cm,0.12cm);},
  legend style={qlu legend},
]
\addplot[qlu dir bar] coordinates {(cu-Dir,22.78)};
\addlegendentry{cu-Dir}
\addplot[qlu emu bar] coordinates {(cu-Emu,14.42)};
\addlegendentry{cu-Emu}
\addplot[qlu pass bar] coordinates {(QLU-5,3.668) (QLU-7,6.257)};
\addlegendentry{QLU, meets target}
\addplot[qlu fail bar] coordinates {(QLU-3,1.920) (QLU-4,2.712)};
\addlegendentry{QLU, misses target}
\addplot[qlu selection bar] coordinates {(QLU-IR,7.254)};
\addlegendentry{QLU-IR selection}
\addplot[qlu pass bar, forget plot] coordinates {(QLU-IR,3.668)};
\node[font=\scriptsize\bfseries, anchor=south] at (axis cs:QLU-IR,7.254) {3.1$\times$};
\end{axis}
\end{tikzpicture}
\caption{Gravity, $\mu=10^{-8}$.}
\label{fig:depth-gravity}
\end{subfigure}
\caption{Time to solution on the B300 at $n=32768$ for cu-Dir, cu-Emu, fixed-depth refinement and QLU-IR, on one problem from each family on which every cu-IR mode fails.
Depth 7 is storage precision.
The bold number is the speedup of QLU-IR, including depth selection, over cu-Dir.}
\label{fig:depth}

\end{figure}
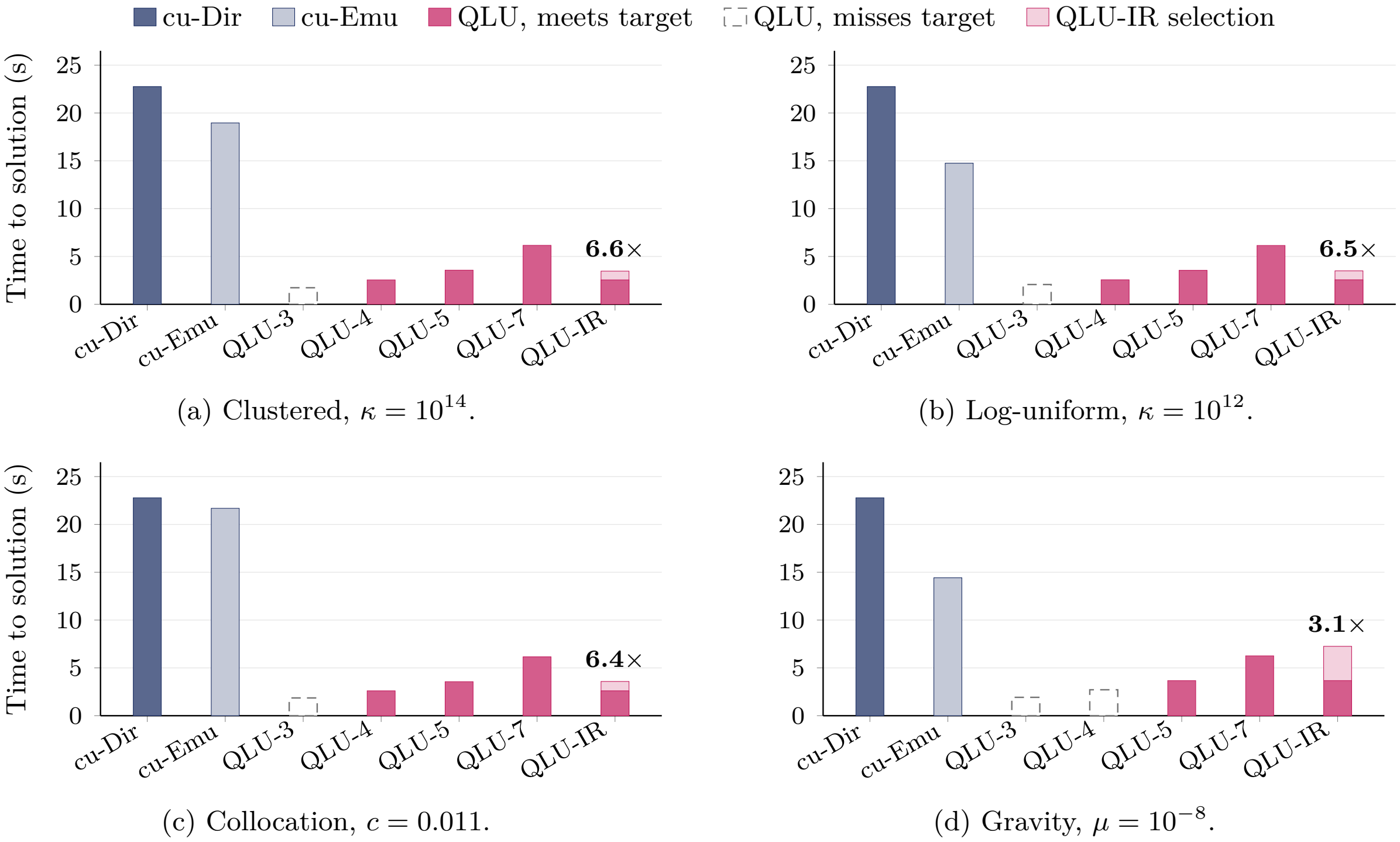

\textit{Factorization accuracy.} Part of this speedup would remain at storage precision, so Fig.~\ref{fig:depth} separates the effect of factorization accuracy from that of depth selection, on one problem from each family on which every cu-IR mode fails.
Depth 3, which carries the accuracy of FP32, misses the target on all four problems.
On the clustered, log-uniform and collocation problems, depth 4, one level beyond FP32, meets the target in $2.55$--$2.60$~s.
Refinement from a factorization at storage precision, depth $k_T=7$, takes $6.15$--$6.26$~s, $3.6$--$3.7\times$ faster than cu-Dir.
Since depths 4 and 7 share the same 49-bit working and residual precision, the $2.4\times$ between them is due to factorization accuracy alone.
There QLU-IR accepts depth 4 at the first attempt and is $6.4$--$6.6\times$ faster than cu-Dir, the difference from depth 4 alone being the selection cost of about $1.0$~s.
The gravity problem needs depth 5, two levels beyond FP32, and QLU-IR, which first rejects an insufficient depth, is $3.1\times$ faster than cu-Dir.

\subsection{Application Matrices and Larger Problems}
\label{subsec:further}
\textit{Collocation matrices.} Unlike the synthetic spectra of Table~\ref{tab:perf}, these unsymmetric matrices arise from a mesh-free discretization of a Poisson problem, and their conditioning is set by the shape parameter $c$.
At $c=0.006$ and $0.007$, GMRES-based cu-IR from an FP32 factorization converges in $0.75$--$0.90$~s.
At $c=0.008$ to $0.012$, with $\cond(A,x)$ from $5.5\times10^{10}$ to $4.5\times10^{11}$, none of the twelve cu-IR modes meets the target, and one level beyond FP32, depth 4, suffices; at $c=0.014$ two are needed.
The change is not a threshold in the condition number, since $\kappa_2$ at $c=0.007$ exceeds that at $c=0.008$.
Where cu-IR fails, QLU-IR takes $3.58$--$3.63$~s on the B300, against $22.8$~s for cu-Dir and $21.6$--$22.2$~s for cu-Emu.
On the RTX 5090, QLU-IR takes $3.2$--$3.3$~s on these matrices against $11.0$--$11.2$~s for cu-Emu.

\textit{Gravity matrices.} These symmetric matrices discretize a first-kind integral equation and are regularized by the shift $\mu$.
No cu-IR mode meets the target at either shift.
At $\mu=10^{-7}$ and $10^{-8}$, with $\cond(A,x)=4.6\times10^{10}$ and $4.7\times10^{11}$, depth 5 is needed, two levels beyond FP32.
The log-uniform problems need only depth 4 at a similar $\cond(A,x)$, so the required depth depends on more than the condition number, which is why QLU-IR monitors the convergence of refinement directly.
Depth selection rejects one or two depths first.
At $\mu=10^{-7}$ refinement from depth 5 converges, but its correction ratios have median $0.86$, so the acceptance test rejects it as slowly contracting and accepts depth 6.
QLU-IR therefore takes $12.1$~s and $7.3$~s on the B300 against $14.6$~s and $14.4$~s for cu-Emu.
cu-Dir and cu-Emu meet the target on all collocation and gravity matrices.

\textit{Larger problems.} Above $n=46340$ cu-IR cannot run, because of its 32-bit indexing.
At $n=49152$ on the B300, on the log-uniform problems where every cu-IR mode fails at $n=32768$, QLU-IR takes $10.2$--$10.3$~s and meets the target, $3.8\times$ faster than cu-Emu and $7.4\times$ faster than cu-Dir.

\subsection{Effect of Slicing Depth on the Propagated Error}
\label{subsec:depth-error}

\textit{Per-level error reduction.} On the tested matrices, the propagated error decreases geometrically with slicing depth until it reaches the storage-precision floor.
Over the $58$ matrices of the slicing-error study at $n=2048$, one additional slice level reduces the spectral radius of $E$ by about $220\times$ under RN and $120\times$ under SR, so each level gains about $7.8$ and $6.9$ bits, respectively, against a nominal $7.99$.
At the floor, $\norm{E}_2$ reaches $11$--$21\,\cond(A)u$ under SR on the clustered family, which motivates the remainder estimate $\bar\eta=20\cond(A)u$ of Sec.~\ref{subsec:certify}.

\textit{FP32 and FP64 comparison.} Table~\ref{tab:ladder} compares QLU factorizations with FP32 and FP64 factorizations on the SuiteSparse matrices and the spectral families at $\kappa\le10^{12}$.
In every family FP32 lies between depths 2 and 4, and depths 4 to 6 lie between FP32 and FP64, a range that no hardware precision provides.
The depths that restore convergence where FP32 fails, 4 and 5, are the first two of this range.
On the arithmetic family refinement meets the target on two of the six problems already at depths 1 and 2, where the median $\norm{E}_2$ exceeds $10^4$, and on all six from depth 5.

\textit{GMRES comparison.} Where GMRES($m$) with $m\le8$ converges from a factorization one or two levels too shallow for stationary refinement, it takes $1.07$--$10.1\times$ as long as stationary refinement from the deeper one, so QLU-IR adds slice levels rather than Krylov work.

\begin{table}[tbp]
\caption{Median $\norm{E}_2$ by factorization and matrix family.}
\label{tab:ladder}
\centering
\small
\setlength{\tabcolsep}{3pt}
\begin{tabular}{@{}lrrrrr@{}}
\toprule
Factorization & Bits & Clustered (12) & Log-uniform (12) & Arithmetic (6) & SuiteSparse (5) \\
\midrule
QLU, $k_T{=}1$ & 8 & 8e2 (3) & 2e3 (4) & 1e5 (2) & 3e3 (1) \\
QLU, $k_T{=}2$ & 16 & 3e0 (8) & 9e0 (6) & 1e4 (2) & 2e1 (5) \\
FP32 & 24 & 2e-1 (8) & 5e-1 (10) & 9e0 (3) & 7e-2 (5) \\
QLU, $k_T{=}3$ & 24 & 1e-2 (10) & 3e-2 (10) & 9e1 (3) & 2e-1 (5) \\
QLU, $k_T{=}4$ & 32 & 5e-5 (12) & 1e-4 (12) & 4e-1 (5) & 1e-3 (5) \\
QLU, $k_T{=}5$ & 40 & 2e-7 (12) & 6e-7 (12) & 2e-3 (6) & 5e-6 (5) \\
QLU, $k_T{=}6$ & 48 & 1e-8 (12) & 2e-8 (12) & 8e-6 (6) & 2e-8 (5) \\
FP64 & 53 & 1e-10 (12) & 1e-9 (12) & 3e-8 (6) & 2e-10 (5) \\
\bottomrule
\end{tabular}

\vspace{3pt}\footnotesize In parentheses, the number of problems, out of the number in the header, on which stationary refinement meets the target.
\end{table}

\subsection{Accuracy and Cost of Depth Selection}
\label{subsec:apost}
\textit{Held-out accuracy.} Since the acceptance test uses information from the current solve, we evaluate it on eight matrices from the clustered, log-uniform, collocation and gravity families at $n=32768$, with $30$ right-hand sides each that were not used in choosing the acceptance conditions.
All $240$ solves accept a depth and meet the target, with forward errors at most $0.49$ of it.
At $c=0.014$, where depth 4 misses the target, the acceptance test rejects it on all $30$ right-hand sides and accepts depth 5.
The condition $\varepsilon_f\le1/2$ is essential.
Without it, depth 4 is accepted on the clustered problem at $\kappa=10^{15}$ with a forward error $88\times$ the target, because $\widehat c$, computed through the insufficient factorization, is about $60$ times too large.
The forward-error condition also rejects fixed depth 3 on the clustered problem at $\kappa=10^{14}$, and it adds a median of $4\%$ to the total time.
The acceptance test is what permits a depth below storage precision.

\begin{figure}[tbp]
\centering
\begin{tikzpicture}
\begin{axis}[
  qlu axis,
  xbar=0pt,
  width=0.8\columnwidth,
  height=2.85in,
  xmin=0, xmax=24.5,
  ymin=0.3, ymax=12.7,
  y dir=reverse,
  ytick={1,2,3,4,5.5,6.5,7.5,8.5,9.5,11,12},
  yticklabels={{Clustered $\kappa=10^{14}$ [4]},{Clustered $\kappa=10^{15}$ [5]},{Log-uniform $\kappa=10^{12}$ [4]},{Log-uniform $\kappa=10^{13}$ [4]},{Collocation $c=0.008$ [4]},{Collocation $c=0.010$ [4]},{Collocation $c=0.011$ [4]},{Collocation $c=0.012$ [4]},{Collocation $c=0.014$ [5]},{Gravity $\mu=10^{-7}$ [6]},{Gravity $\mu=10^{-8}$ [5]}},
  ytick style={draw=none},
  xtick={0,5,10,15,20},
  xmajorgrids,
  xlabel={Time to solution (s)},
  bar width=2.7pt,
  legend columns=2,
  legend image code/.code={\draw[#1] (0cm,-0.08cm) rectangle (0.25cm,0.12cm);},
  legend style={qlu legend, at={(0.5,1.02)}, anchor=south},
]
\addplot[qlu dir bar, bar shift=4.0pt] coordinates {
  (22.78,1) (22.78,2) (22.78,3) (22.78,4)
  (22.78,5.5) (22.78,6.5) (22.78,7.5) (22.78,8.5) (22.78,9.5)
  (22.78,11) (22.78,12)
};
\addlegendentry{cu-Dir}

\addplot[qlu emu bar, bar shift=0pt] coordinates {
  (18.956,1) (14.746,3) (14.775,4)
  (22.215,5.5) (21.873,6.5) (21.676,7.5) (21.575,8.5) (21.351,9.5)
  (14.558,11) (14.421,12)
};
\addlegendentry{cu-Emu}

\addplot[qlu selection bar, bar shift=-4.0pt] coordinates {
  (3.467,1) (7.090,2) (3.496,3) (3.501,4)
  (3.602,5.5) (3.590,6.5) (3.581,7.5) (3.622,8.5) (7.113,9.5)
  (12.055,11) (7.254,12)
};
\addlegendentry{QLU-IR selection}
\addplot[qlu pass bar, bar shift=-4.0pt] coordinates {
  (2.548,1) (3.560,2) (2.558,3) (2.559,4)
  (2.597,5.5) (2.598,6.5) (2.600,7.5) (2.615,8.5) (3.587,9.5)
  (4.855,11) (3.668,12)
};
\addlegendentry{QLU-IR accepted depth}

\end{axis}
\end{tikzpicture}
\caption{Time to solution on the B300 at $n=32768$ for cu-Dir, cu-Emu and QLU-IR, with the QLU-IR time split into the accepted depth and depth selection.
The accepted depth is in brackets.}
\label{fig:selector}

\end{figure}
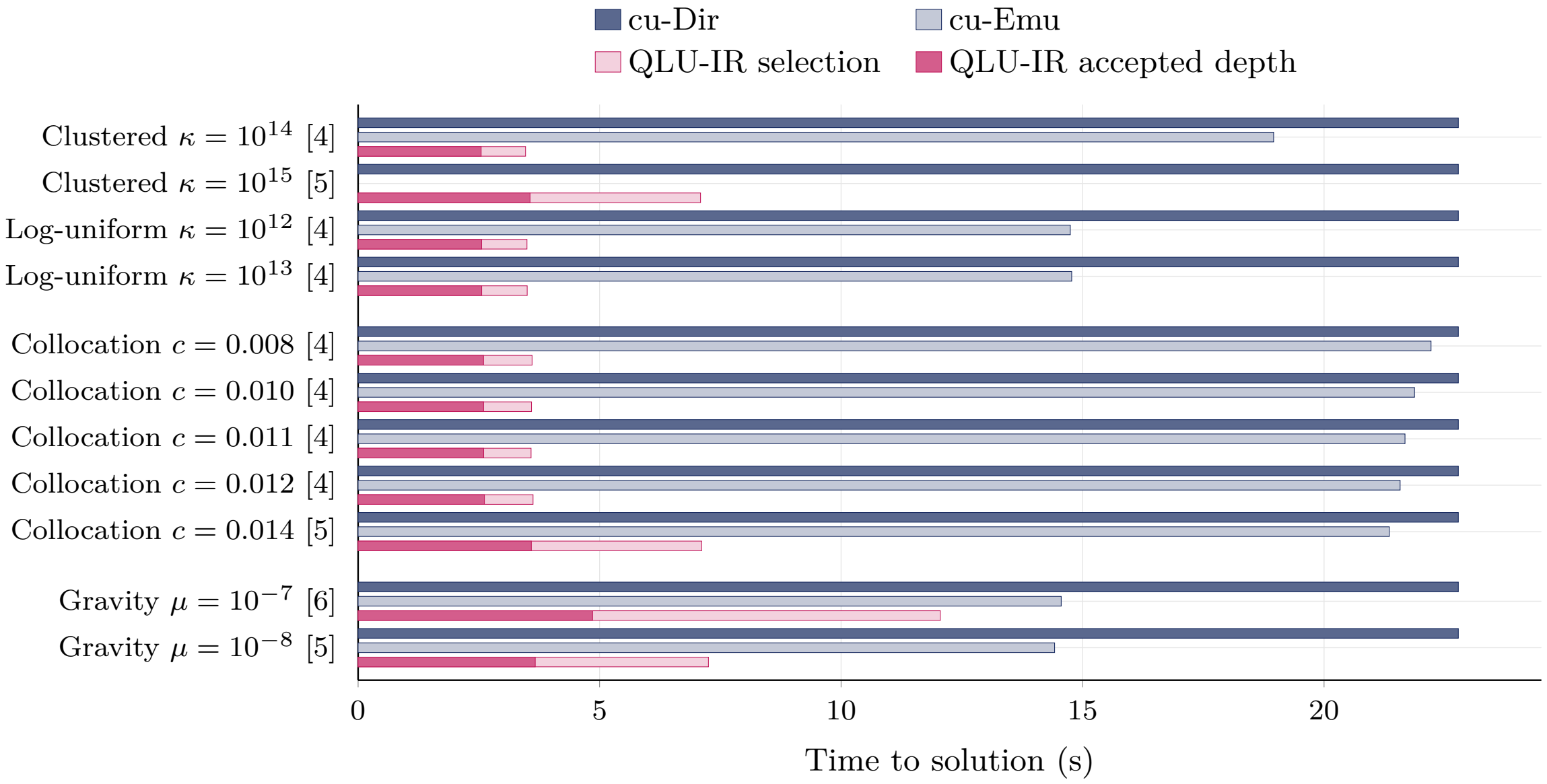

\textit{Selection cost.} Fig.~\ref{fig:selector} splits the time of QLU-IR on the B300 into the factorization and solve at the accepted depth and the depth selection that precedes it.
The depth-1 factorization, the condition estimate and the forward-error estimate take about $1.0$~s whenever the accepted depth exceeds 1.
This is the whole cost of selection where the first depth tried is accepted, as on the hardest clustered and log-uniform problems and on the collocation matrices at $c=0.008$ to $0.012$.
Each rejected depth adds a full factorization, so that at $c=0.014$ and on the gravity matrices selection takes half of the time or more.
Over the eleven synthetic problems timed with both starting depths, starting two levels below the depth estimate instead of at it reduces the total time from $51.8$~s to $40.1$~s.
It saves $1.8$--$9.6$~s on each of the five hardest clustered and log-uniform problems, where the depth estimate is two levels too deep.

\subsection{Validation of the Error Analysis}
\label{subsec:certify}

\textit{Rounding modes.} SR is the setting of the analysis because its errors are conditionally centered, and RN is the setting of the solver because it is more accurate at the same depth.
Across $222$ paired factorizations of $37$ problems, the RN error is typically five times smaller than the SR error, and in every case in which the SR factorization satisfies $\norm{E}_2<1/2$, the RN factorization does as well and refinement from it meets the target.

\textit{Second-moment accuracy.} On $222$ SR factorizations at $n$ from $2048$ to $6001$, $\sqrt{V_F}/\norm{Z}_F$ lies in $[0.96,1.04]$, consistent with~Eq.~\eqref{eq:second-moment}, and since $\sqrt{V_F}$ estimates a Frobenius norm, it exceeds $\norm{E}_2$ by a median factor of $1.03$ to $3.8$ across the families, so the model errs toward deeper depths.

\textit{Plug-in evaluation.} We evaluate the sufficient-depth criterion offline at $n\le4096$, with $A^{-1}$ formed explicitly, $\bar v$ and $\bar b$ set to the realized $V_F$ and $b_{\max}$ of the factorization at each depth, and $\bar\eta=20\cond(A)\,u$, the measured storage-precision floor of refinement.
The theorem requires deterministic thresholds, so this is a plug-in evaluation and not a guarantee with prescribed probability; the plug-in depth is the smallest $k$ that satisfies the criterion at $\delta=0.05$ with these realized values.
Table~\ref{tab:rules} compares depth rules against an exhaustive search over the depths of the two operands of the trailing update.
The plug-in depth gives a factorization from which refinement meets the target on all $52$ cases, at $1.88\times$ the integer-product cost of the cheapest symmetric SR factorization that meets it on the synthetic families and $2.57\times$ over all cases, or $2.56\times$ and $3.18\times$ against the cheapest RN factorization, where a case with no depth $k\le6$ meeting the target counts as $k=7$.

\textit{Condition-number rules.} The exact Skeel rule of Eq.~\eqref{eq:skeel} meets the target on all $52$ cases at a cost no higher than that of the plug-in depth.
With the estimated Skeel condition number it misses the target on one case, so QLU-IR uses it to start the search and leaves the decision to the acceptance test.
The same rule with the normwise condition number $\kappa_\infty(A)=\norm{A}_\infty\norm{A^{-1}}_\infty$ also meets the target but costs $2.92\times$ against $1.96\times$, since $\kappa_\infty(A)$ is never smaller than $\cond(A)$ and so never gives a shallower depth.

\textit{Norm-condition conservatism.} The norm condition $\norm{E}_2<1/2$ is conservative by about one slice level, consistent with the cost above.
Where refinement meets the target from a depth with $\norm{E}_2\ge1/2$, $\rho(M)$ is smaller than $\norm{E}_2$ by a median factor of $56$.
On the clustered and log-uniform families at $\kappa=10^{12}$, depth 4 gives $\norm{E}_2$ between $0.84$ and $2.6$ but $\rho(M)$ between $0.005$ and $0.16$.
The correction ratios of Algorithm~\ref{alg:qlu} measure this contraction directly, so a search that starts below the depth estimate finds the shallowest depth at which refinement converges.

\begin{table}[tbp]
\caption{Depth rules against exhaustive search at $n=2048$.}
\label{tab:rules}
\centering
\small
\setlength{\tabcolsep}{4pt}
\begin{tabular}{@{}llrrr@{}}
\toprule
& & & \multicolumn{2}{c}{Cost} \\
\cmidrule(l){4-5}
Rule & Rounding & Target Met. & Synth. & All \\
\midrule
Criterion, plug-in & SR & 52/52 & 1.88 & 2.57 \\
Skeel, exact & RN & 52/52 & 1.83 & 1.96 \\
Skeel, estimated & RN & 51/52 & 1.80 & 1.94 \\
$\kappa_\infty$ & RN & 52/52 & 2.24 & 2.92 \\
\bottomrule
\end{tabular}

\vspace{3pt}\footnotesize In this depth-rule study, target met means a forward error within Eq.~\eqref{eq:target} after 40 refinement steps.
Cost is the integer-product count over that of the cheapest factorization meeting it, on the synthetic families and on all cases, among symmetric SR factorizations for the SR row.
\end{table}

\section{Discussion}
\label{sec:discussion}
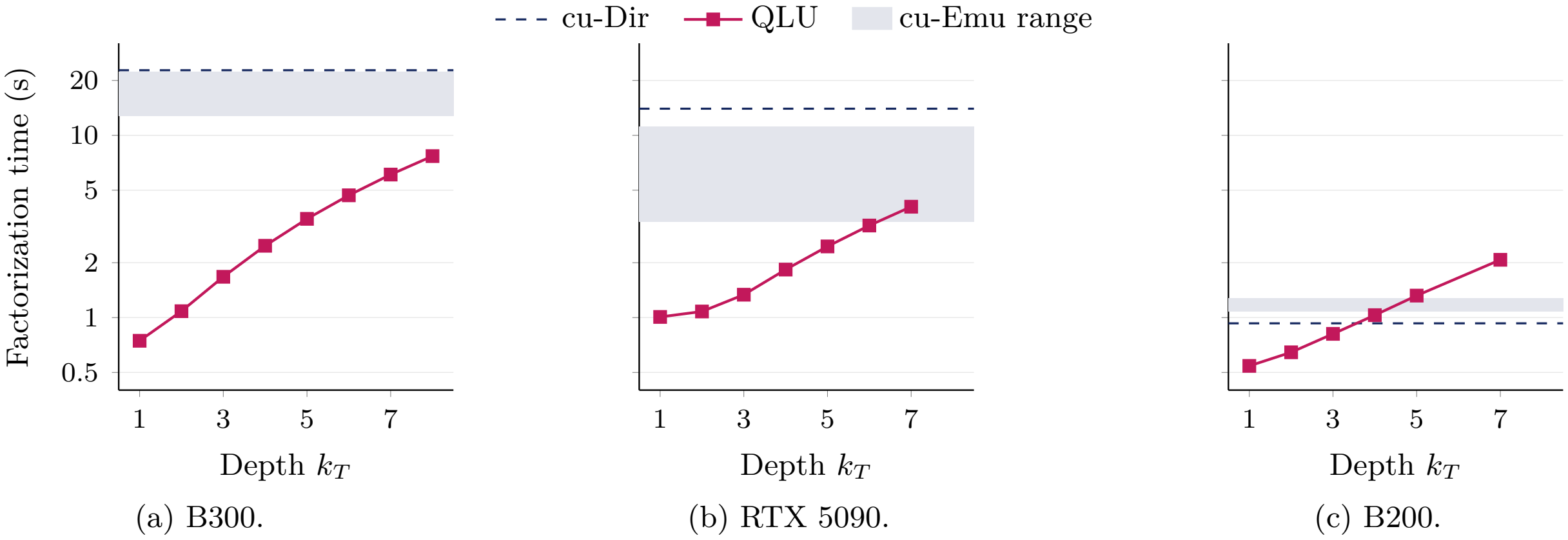
\begin{figure}[tbp]
\centering
\pgfplotslegendfromname{costlegend}\par\vspace{-0.2em}

\begin{subfigure}[t]{0.26\textwidth}
\centering
\begin{tikzpicture}
\begin{axis}[
  qlu axis,
  ymode=log,
  scale only axis,
  width=0.8\linewidth,
height=1.4in,
  xmin=0.5, xmax=8.5,
  ymin=0.4, ymax=32,
  xtick={1,3,5,7},
  ytick={0.5,1,2,5,10,20},
  yticklabels={0.5,1,2,5,10,20},
  xlabel={Depth $k_T$},
  ylabel={Factorization time (s)},
]
\fill[navy!12, draw=none] (axis cs:0.5,12.8) rectangle (axis cs:8.5,22.4);
\addplot[qlu dir, domain=0.5:8.5, samples=2] {22.76};
\addplot[qlu selected] coordinates {(1,0.746) (2,1.084) (3,1.674) (4,2.477) (5,3.481) (6,4.687) (7,6.091) (8,7.693)};
\end{axis}
\end{tikzpicture}
\caption{B300.}
\label{fig:cost-b300}
\end{subfigure}\hfill
\begin{subfigure}[t]{0.26\textwidth}
\centering
\begin{tikzpicture}
\begin{axis}[
  qlu axis,
  ymode=log,
  scale only axis,
  width=0.8\linewidth,
height=1.4in,
  xmin=0.5, xmax=8.5,
  ymin=0.4, ymax=32,
  xtick={1,3,5,7},
  ytick={0.5,1,2,5,10,20},
  yticklabels={},
  xlabel={Depth $k_T$},
  ylabel={},
]
\fill[navy!12, draw=none] (axis cs:0.5,3.37) rectangle (axis cs:8.5,11.2);
\addplot[qlu dir, domain=0.5:8.5, samples=2] {14.0};
\addplot[qlu selected] coordinates {(1,1.008) (2,1.080) (3,1.335) (4,1.834) (5,2.457) (6,3.200) (7,4.057)};
\end{axis}
\end{tikzpicture}
\caption{RTX 5090.}
\label{fig:cost-5090}
\end{subfigure}\hfill
\begin{subfigure}[t]{0.26\textwidth}
\centering
\begin{tikzpicture}
\begin{axis}[
  qlu axis,
  ymode=log,
  scale only axis,
  width=0.8\linewidth,
height=1.4in,
  xmin=0.5, xmax=8.5,
  ymin=0.4, ymax=32,
  xtick={1,3,5,7},
  ytick={0.5,1,2,5,10,20},
  yticklabels={},
  xlabel={Depth $k_T$},
  ylabel={},
  legend to name=costlegend,
  legend columns=3,
  legend style={qlu legend},
]
\fill[navy!12, draw=none] (axis cs:0.5,1.08) rectangle (axis cs:8.5,1.28);
\addplot[qlu dir, domain=0.5:8.5, samples=2] {0.93};
\addlegendentry{cu-Dir}
\addplot[qlu selected] coordinates {(1,0.543) (2,0.645) (3,0.814) (4,1.031) (5,1.320) (7,2.075)};
\addlegendentry{QLU}
\addlegendimage{legend image code/.code={\fill[navy!12] (0cm,-0.1cm) rectangle (0.4cm,0.12cm);}}
\addlegendentry{cu-Emu range}
\end{axis}
\end{tikzpicture}
\caption{B200.}
\label{fig:cost-b200}
\end{subfigure}
\caption{QLU factorization time against slicing depth at $n=32768$.
The band is the range of cu-Emu over the matrices tested.}
\label{fig:cost}

\end{figure}

\textit{Cost model.} Whether an intermediate depth is faster than FP64 on a given GPU follows from the cost of a QLU factorization at each depth, which Fig.~\ref{fig:cost} shows for the three GPUs.
This cost follows $T_0+c\,k(k+1)/2$.
The first term is independent of the depth, and the second accounts for the $k(k+1)/2$ integer products of each trailing update.
The constants are $(T_0,c)=(0.50,0.200)$~s on the B300, $(0.74,0.117)$~s on the RTX 5090 and $(0.49,0.054)$~s on the B200.
On the B300, this form reproduces the measured times at depths 2 to 8 to within $2\%$.
A depth $k$ is cheaper than an FP64 factorization that takes $T_{64}$ when $c\,k(k+1)/2<T_{64}-T_0-T_{\rm sel}$, where $T_{\rm sel}$ is the cost of depth selection.
On the B300, every depth through 8 costs less than both cu-Dir and cu-Emu.
On the RTX 5090, every depth costs less than cu-Dir.
There, cu-Emu takes between $3.4$~s and $11.2$~s depending on the matrix.
An intermediate depth is therefore comparable to cu-Emu on the log-uniform problems and more than three times faster on the collocation matrices.
On the B200, depth 4 takes $1.03$~s against $0.93$~s for cu-Dir, so FP64 remains the cheaper fallback there.

\textit{Selection-cost reduction.} Depth selection costs about $1.0$~s on the B300 when the first depth is accepted, and $0.75$~s of this is the depth-1 factorization that supplies the condition estimate (Fig.~\ref{fig:cost}).
When QLU-IR follows a failed hardware-precision attempt, as in Sec.~\ref{subsec:perf}, the factors of that attempt already exist.
Estimating the condition number through them would remove most of the selection cost, and we leave this to future work.

\textit{Solver implications.} Hardware-precision refinement should be attempted first, since it is the fastest method where it converges.
Where it fails on the problems tested here, the factorization needs only one or two slice levels more accuracy than FP32, and on GPUs with low native FP64 throughput, integer slicing provides it at a fraction of the cost of FP64.
Which case applies cannot be determined in advance, so the accuracy of an emulated factorization used as a preconditioner should be chosen from the behavior of refinement.
cuSOLVER exposes the number of mantissa bits of its FP64 emulation~\cite{cusolver}, and an acceptance test like that of QLU-IR could select this number as it selects the slicing depth.
A benchmark rule that fixes a minimum factorization precision, as the mixed-precision benchmark HPL-MxP does at 16 bits~\cite{dongarra2026hplmxp}, would exclude shallow sliced factorizations even where refinement converges from them.

\textit{Other sliced kernels.} The selection in QLU-IR uses only two properties of QLU, an accuracy and a cost that both grow with a discrete parameter.
Any emulated factorization with these properties can take its place.
With the triangular product the cost grows as $k(k+1)/2$, so the shallowest sufficient depth matters most.
Ozaki-II~\cite{ozaki2ii} needs fewer products for the same accuracy, so its cost would grow more slowly with the depth.
The saving from a shallow depth would then be smaller, and so would the cost of a rejected depth.

\section{Conclusion}
We presented QLU-IR, which replaces the FP64 fallback of MPIR with an integer-sliced LU factorization and selects its depth at run time from the behavior of refinement.
Our error analysis relates the slicing depth to the propagated factorization error that governs refinement and, under stochastic rounding, yields a criterion for a sufficient depth.
Where hardware-precision refinement fails, one or two slice levels beyond FP32 accuracy restore convergence on the tested problems, and on the B300 QLU-IR is up to $6.6\times$ faster than native FP64.
The same selection should apply to any emulated factorization whose accuracy is adjustable, including vendor emulation with a reduced number of mantissa bits.
When an emulated factorization serves as a refinement preconditioner, its accuracy should be chosen from what refinement requires, not from FP64 equivalence.

\bibliographystyle{plainnat}
\bibliography{references}

\end{document}